\documentclass[preprint,pre,floats,aps,amsmath,amssymb,notitlepage,superscriptaddress,onecolumn]{revtex4-2}

\usepackage{graphicx}
\usepackage{xcolor}
\usepackage{amsmath}
\usepackage{array}
\usepackage{booktabs}
\usepackage{longtable}
\usepackage{comment}
\usepackage{placeins}
\usepackage{hyperref}
\hypersetup{hidelinks}

\providecommand{\colrule}{\midrule}
\providecommand{\botrule}{\bottomrule}

\begin{document}

\title{Socio-Governance Factors and Crop Price Volatility: Evidence from Madhya Pradesh}

\author{Manya Khanna}
\thanks{These authors contributed equally to this work.}
\affiliation{Institute for Interdisciplinary Research, New Delhi 110074, India}
\affiliation{Center for Creative Leadership, Gurugram, Haryana 122098, India}

\author{Rajiba Lochan Sahoo}
\thanks{These authors contributed equally to this work.}
\affiliation{Institute of Chemical Technology, Mumbai, Maharashtra 400019, India}

\author{Abbinav Sankar Kailasam}
\affiliation{Institute for Interdisciplinary Research, New Delhi 110074, India}

\author{Ashok Kumar}
\affiliation{School of Computational and Integrative Sciences, Jawaharlal Nehru University, New Delhi 110067, India}

\author{Amiya Ranjan Bhowmick}
\affiliation{Institute for Interdisciplinary Research, New Delhi 110074, India}
\affiliation{Institute of Chemical Technology, Mumbai, Maharashtra 400019, India}

\author{Sudeep Shukla}
\affiliation{Institute for Interdisciplinary Research, New Delhi 110074, India}

\author{Priya Gupta}
\affiliation{Institute for Interdisciplinary Research, New Delhi 110074, India}
\affiliation{Atal Bihari Vajpayee School of Management and Entrepreneurship, Jawaharlal Nehru University, New Delhi 110067, India}

\author{Sourish Das}
\affiliation{Institute for Interdisciplinary Research, New Delhi 110074, India}
\affiliation{Chennai Mathematical Institute, H1 SIPCOT IT Park, Siruseri, Chennai 603103, India}

\author{Anirban Chakraborti}
\email{anirban@jnu.ac.in}
\affiliation{Institute for Interdisciplinary Research, New Delhi 110074, India}
\affiliation{School of Computational and Integrative Sciences, Jawaharlal Nehru University, New Delhi 110067, India}

\date{\today}

\begin{abstract}
Understanding the determinants of agricultural price volatility is important for designing policies that protect farmer incomes and improve market stability. This study examines whether district-level socio-economic and infrastructure conditions are associated with crop price volatility in Madhya Pradesh between 2006 and 2020. We compare wheat, which is supported by more extensive government procurement, with soybean, which is more closely linked to international commodity markets. Annual district-level volatility is estimated from monthly wholesale prices using EGARCH models and analysed in a two-way fixed effects framework with Driscoll-Kraay standard errors. In the main specification, net irrigated area, per-capita electricity consumption, and agricultural labour are statistically associated with wheat volatility. For soybean, the negative association with per-capita electricity consumption remains statistically significant under the CCE robustness specification, while the labour association does not. Post-estimation tests find no statistically significant residual cross-sectional dependence for wheat, whereas dependence remains for soybean after the CCE adjustment. In a separate monthly prediction exercise, including MSP improves wheat predictions during the 2024 comparison period but does not improve soybean predictions. These results are predictive rather than evidence of an independent price-stabilising effect of MSP. Overall, the findings point to differences in how local conditions are associated with volatility across the two crops, while the sources of the remaining common movements require further investigation.

\vspace{6pt}
\end{abstract}


\maketitle

\section{Introduction}
\label{sec:intro}

Many real-life systems that we commonly encounter, such as financial markets, food supply chains, ecology, and climate, are called ``complex systems'' since they consist of many interacting parts whose collective behavior cannot be understood by studying the parts in isolation~\cite{may1972,levin1998,mitchell2009,ladyman2013}. In ecosystems, patterns at higher levels emerge from local interactions among organisms and their environment~\cite{levin1998}; in markets, prices emerge in the same way from the decisions of many interacting buyers and sellers~\cite{arthur1999}. Such systems can rarely be described by exact equations, so they are studied through statistical patterns in their fluctuations and correlations, which also indicate how resilient they are to shocks~\cite{holling1973,scheffer2009,chakraborti2011}. Agricultural markets are also a system of this kind: prices emerge from the interactions of farmers, traders, \textit{mandis}, procurement agencies, and international buyers, linked across district, national, and global levels~\cite{simon1962}. Price volatility is therefore a collective property of the market, and understanding it requires asking at which of these levels it is generated.

Three ideas from complex systems research guide the present study. First, such systems are organized in multiple levels, and each level is only partly independent of the others: the behavior of a subsystem depends both on its own conditions and on how strongly it is coupled to the larger system around it~\cite{simon1962,levin1998}. In India, a district market is one such subsystem, linked upward to state and national institutions such as the ``Minimum Support Price'' (MSP) and, for some crops, to international markets. Second, when coupling to higher levels is strong, local conditions explain only a small part of what is observed, and effective responses need to act at the level where the variation arises~\cite{baryam2004}. Third, common movement across many units is itself informative: when units fluctuate together, this points to shared market forces acting on the whole system, as seen in financial markets and in global food trade networks~\cite{chakraborti2011,puma2015}. Together, these ideas suggest that the relationship between local infrastructure and price volatility may depend on the wider market in which a crop is traded. Common movements across districts can indicate that shared influences are present, but they do not, by themselves, identify the source or the level at which those influences originate.

Agriculture and allied activities account for 46.1 percent of India’s workforce, making the sector central to rural livelihoods and food security \cite{EconomicSurvey2025_26_Ch6}. Agricultural price volatility is important to study because large and unexpected changes in prices can adversely affect both farmers and consumers and create risks for food security \cite{FAO2010}. For producers, sharp price declines can translate into substantial income risk, while sudden increases in food prices can place additional pressure on households. This is particularly relevant in India, where food accounted for 47.04 percent of rural household consumption expenditure and 39.68 percent of urban household consumption expenditure in 2023–24~\cite{HCES2024}. Ensuring that crop prices remain reasonably stable is therefore an important challenge for agricultural policy in India.

The Minimum Support Price (MSP) is a key element of India's agricultural policy and is announced before each sowing season based on recommendations from the Commission for Agricultural Costs and Prices (CACP)~\cite{GoI2021MSP}. Although MSP is intended to support agricultural prices and farm incomes, its impact ultimately depends on how effectively procurement takes place. Evidence from Madhya Pradesh shows that a substantial share of wheat and soybean is still sold below the announced MSP, suggesting that farmers often receive prices that differ from the official support price~\cite{sindhuja2024}. This gap between announced and realised prices provides an important institutional context for examining whether MSP contains additional information for predicting monthly market prices, and whether that information differs across crops with different market structures. Predictive performance alone, however, cannot establish whether MSP functions as an effective price floor.

Existing research has examined the effects of MSP on agricultural prices in Madhya Pradesh, including for wheat and soybean~\cite{sindhuja2024}. Research has also examined patterns and seasonality in agricultural price volatility in India, while considering the association of market arrivals and rainfall with agricultural prices~\cite{Yeasin2023}. Comparative less attention has been given to whether local socio-governance conditions, including irrigation, per-capita electricity consumption, and agricultural labour availability, influence the stability of crop prices rather than simply their average level. This distinction matters for policy because changes in average prices do not necessarily eliminate the income risk associated with price fluctuations. Moreover, local, national, and global influences on volatility are usually studied separately rather than as connected levels of one price system.

This paper addresses two related questions. \textit{Are district-level socio-economic and infrastructure conditions associated with crop price volatility after accounting for district and year fixed effects? Does including the MSP improve one-month-ahead predictions of monthly prices beyond recent price dynamics, and does this predictive contribution differ between wheat and soybean?}
To answer these questions, we analyse district level data from Madhya Pradesh, comparing wheat and soybean, two crops that differ in their exposure to global markets. Wheat is a \textit{rabi} (winter) crop and is subject to extensive government procurement through the MSP system~\cite{GoI2021MSP,GoI2024WheatProcurement}. Soybean is a \textit{kharif} (monsoon) oilseed~\cite{GoI2021MSP}, and evidence from the USDA shows that India’s domestic soybean prices have become closely connected with global soybean prices, with international soybean price movements transmitting substantially to domestic prices~\cite{USDA2025Soybean}. This difference provides a useful basis for comparing a crop operating within a relatively extensive domestic procurement system with one that is more exposed to international commodity markets. The comparison motivates examining whether district-level volatility patterns differ across these market settings. The present analysis does not directly measure the strength of the links between district markets, national procurement, and international prices.

Methodologically, the paper combines established econometric tools to address this research question. We estimate district level annual price volatility using EGARCH models, which capture time varying conditional volatility and allow asymmetric responses to positive and negative price shocks~\cite{nelson1991}. Before estimating the panel regressions, we explicitly test for cross sectional dependence across districts~\cite{pesaran2015}. Beyond its role as a diagnostic, this test indicates whether volatility moves together across districts. It does not identify which common factors, if any, are responsible for that dependence. Since districts face common annual influences, including national agricultural policies and broad climatic conditions, conventional standard errors may yield misleading inference. We therefore report two way fixed effects estimates with Driscoll Kraay standard errors, which are designed to provide inference that is robust to heteroskedasticity, serial correlation, and cross sectional dependence~\cite{driscollkraay1998,pesaran2015}. We complement this analysis with a one month ahead nowcasting exercise for the prices of both crops.

This study builds on our earlier work~\cite{kailasam2025}, which examined the meteorological and spatial drivers of crop price volatility in Madhya Pradesh. Here we focus instead on the socio-governance dimension, asking whether local institutions and infrastructure are associated with lower price volatility once broader national influences have been accounted for.
The rest of the article is organised as follows. Section~\ref{sec:literature} reviews the literature, Section~\ref{sec:datamethods} describes the data and methods, Section~\ref{sec:results} presents the results, Section~\ref{sec:discussion} discusses the findings and limitations, and Section~\ref{sec:conclusion} concludes.

\section{Literature Review}
\label{sec:literature}

Agricultural price volatility arises from multiple and often interacting sources, ranging from global market conditions to local production and market institutions. At the international level, Gilbert and Morgan~\cite{gilbertmorgan2010} show that the 2007--08 food price crisis reflected not only supply-side fundamentals but also the amplifying effects of thin international markets, export restrictions, and speculative demand. Their analysis highlights that agricultural price volatility is a systemic feature of market organisation rather than simply the consequence of weather or production shocks. At the local level, market institutions remain equally important. Surveying evidence from sub-Saharan Africa, Minot~\cite{minot2014} finds that weaker market infrastructure is consistently associated with higher price volatility, suggesting that
institutional capacity can influence how production shocks translate into market outcomes.

Evidence from India similarly shows that the extent to which local shocks persist depends on how well agricultural markets are integrated. Sekhar~\cite{sekhar2012} finds that Indian commodity markets differ considerably in their degree of spatial integration. Crops with fewer inter-state movement restrictions, such as gram and edible oils, tend to exhibit stronger market integration than crops facing tighter regulatory barriers. Where integration is weak, local supply disruptions are less easily arbitraged across markets, allowing price shocks to persist for longer periods. For wheat specifically, Ghosh~\cite{ghosh2003} reported evidence of spatial cointegration across Indian markets, suggesting that price shocks are transmitted more rapidly across regions. Taken together, these studies indicate that the degree of market integration shapes the extent to which local conditions can influence price volatility, an idea that motivates the comparison between wheat and soybean in the present study.

Measuring agricultural price volatility has likewise evolved beyond simple summary statistics towards models that explicitly account for time-varying uncertainty. The EGARCH model proposed by Nelson~\cite{nelson1991} captures conditional volatility while allowing positive and negative price shocks to have asymmetric effects on future volatility. This feature has made EGARCH and related GARCH models widely used in studies of agricultural commodity markets. For example, Serra and Gil~\cite{serragil2013} employ a multivariate GARCH framework to analyse U.S. corn prices, showing that volatility is closely linked to biofuel markets, stock levels, and broader macroeconomic conditions. Using more than five decades of daily corn and wheat prices, Steen \textit{et al.}~\cite{commodities2010001} find little evidence of a long-run increase in agricultural price volatility despite climate change, attributing this stability to improvements in crop technology, storage, trade integration, and risk management. Similar approaches have also been applied within India. Sekhar \textit{et al.}~\cite{sekhar2017} used GARCH and EGARCH models to examine food inflation and price variability throughout the country, while Bodade \textit{et al.}~\cite{bodade2017} analyzed soybean markets in Madhya Pradesh and reported long-term integration across the Betul, Dewas, Dhar and Indore markets together with relatively low price volatility during the study period. This literature demonstrates that conditional volatility models provide a useful framework for measuring agricultural price volatility, while also highlighting that volatility depends on the capacity of markets and institutions to absorb shocks before they are transmitted into prices.

Another stream of research examines the role of the Minimum Support Price (MSP) in stabilising agricultural prices. Chand~\cite{chand2003} argues that wheat procurement has historically created credible price floors in states where Food Corporation of India operations are sufficiently extensive to absorb market surpluses. However, this stabilising effect has been geographically uneven and depends critically on the scale of government procurement. The contrast is particularly evident for oilseeds. Using AGMARKNET data for Madhya Pradesh, Sindhuja \textit{et al.}~\cite{sindhuja2024} show that increases in MSP raise average market prices but do relatively little to reduce the proportion of produce sold below the announced support price, particularly for soybean. More broadly, procurement under the MSP policy has historically been limited for oilseeds and pulses compared with wheat and rice, reducing the ability of the MSP to function as an effective price floor for these crops. Korekallu Srinivasa \textit{et al.}~\cite{srinivasa2023} arrive at a similar conclusion from a different perspective, showing that awareness of MSP among farmers does not necessarily translate into improved farm-gate prices when procurement is weak.

Taken together, the existing literature points to three broad conclusions. First, agricultural price volatility is shaped by the interaction of market integration, institutional capacity, and broader economic forces. Second, the effectiveness of MSP depends not only on the announced support price but also on the extent to which procurement operations make that price floor credible in practice. Third, conditional volatility models provide a well-established framework for quantifying time-varying price risk. These insights motivate the present analysis of district-level conditions associated with agricultural price volatility and the additional predictive information, if any, contained in the MSP series.

Despite these advances, relatively little attention has been paid to the role of local socio-governance conditions in shaping agricultural price volatility once common national shocks are taken into account. Moreover, it remains unclear whether these relationships vary across crops that differ in their exposure to domestic policy interventions and global commodity markets. This paper addresses these gaps by combining district level estimates of conditional price volatility with socio-governance indicators for wheat and soybean in Madhya Pradesh. In doing so, it provides new evidence on how local institutional conditions influence price risk across commodities characterized by distinct market and policy environments.

\section{Data Sources and Methodology}
\label{sec:datamethods}

\subsection{Institutional Context}

Agricultural commodities in India are traded through regulated wholesale markets administered by Agricultural Produce Market Committees (APMCs), commonly known as \textit{mandis}. Under state APMC legislation, these markets serve as the primary venues for the sale of agricultural produce and maintain records on commodity arrivals and prices~\cite{NITIAayog2018}. The Agricultural Marketing Information Network (AGMARKNET)~\cite{agmarknet}, launched by the Ministry of Agriculture in 2000, compiles and disseminates this information, reporting daily commodity arrivals along with minimum, maximum, and modal prices from wholesale markets across the country~\cite{IES_AGMARKNET}. This study uses AGMARKNET as the primary source of monthly modal price data to construct district level measures of wheat and soybean price volatility.

As discussed in the Introduction, the MSP is a national agricultural price support policy whose effectiveness depends on procurement arrangements. For the present analysis, the relevant institutional distinction is that wheat has historically been subject to more extensive government procurement, while procurement for soybean has been more limited~\cite{GoI2025MSP,sindhuja2024, chand2003}. 

Madhya Pradesh provides an appropriate setting for examining these questions because wheat and soybean are among the state’s major agricultural crops. The state has 11 agro climatic zones, and its agricultural economy is predominantly rainfed, with only about one third of the gross cropped area under irrigation~\cite{ICAR2020MP}. Wheat is an important Rabi crop, while soybean is a major Kharif crop in the state~\cite{ICAR2020MP}. These characteristics provide a useful setting for examining whether local socio governance conditions are associated with agricultural price volatility across districts.


\subsection{Data sets}
\subsubsection{Price Data}

Monthly modal prices for wheat and soybean were obtained from the CEDA Agri-Market Data portal for the period January 2006 to December 2020~\cite{CEDAAgriMarketData}. The portal provides agricultural market price and arrival data from government regulated wholesale markets across India and identifies the Directorate of Marketing and Inspection (DMI), Ministry of Agriculture and Farmers Welfare, Government of India, as the underlying data source~\cite{CEDAAgriMarketData}. For each district, we use the modal price reported for the selected wholesale market. The modal price represents the price occurring most frequently among the reported market transactions. These monthly modal price series are used to construct district level log returns and subsequently estimate crop price volatility. The price data cleaning and construction procedures are described in detail in Appendix~\ref{app:pricedata}.

\subsubsection{Socio-Governance Variables}

The analysis focuses on three district level socio-governance variables that capture complementary dimensions of agricultural capacity and rural development.

\textbf{Net irrigated area (thousand hectares)} measures the extent of irrigated agricultural land within each district and is obtained from IndiaStat Districts~\cite{IndiaStatDistricts}.

\textbf{Per-capita electricity consumption (kilowatt hours per person per year)} is obtained from IndiaStat Districts~\cite{IndiaStatDistricts}. It is reported for the district as a whole and is used as a proxy for the level of electricity infrastructure supporting agricultural production and associated economic activity. It is not a direct measure of agricultural electricity access.

\textbf{Total agricultural labourers (thousand persons)} is drawn from the District Census Handbooks for 2001 and 2011~\cite{CensusDCHB2001,CensusDCHB2011}. For each district, the annual growth factor is calculated as $g_i = (L_{i,2011}/L_{i,2001})^{1/10}$. Values for 2002--2010 are generated through geometric interpolation using this factor, while values for 2012--2020 are extrapolated forward from the 2011 census figure using the same district-specific factor.

Together, these variables represent three complementary dimensions of district level socio-governance conditions: agricultural infrastructure, physical infrastructure, and labour availability. They are used to examine whether changes in local socio-governance conditions are associated with changes in annual crop price volatility after accounting for district and year fixed effects.


\subsection{Statistical Models and estimation}

\subsubsection{Conditional Volatility Estimation}
\label{subsec:egarch}

The first stage of the analysis estimates district level crop price volatility using a univariate Exponential Generalized Autoregressive Conditional Heteroskedasticity (EGARCH) model~\cite{nelson1991}. Monthly log returns are computed separately for each district and crop as

\begin{equation}
r_{ict}=\ln\left(\frac{P_{ict}}{P_{ict-1}}\right)
=\ln(P_{ict})-\ln(P_{ict-1}),
\end{equation}

where $P_{ict}$ denotes the modal price of crop $c$ in district $i$ in month $t$, and $r_{ict}$ denotes the corresponding monthly log return. The conditional variance of the return series is then modelled using the EGARCH specification

\begin{equation}
\begin{array}{rcl}
\ln(\sigma_{ict}^{2}) &=& \omega_{ic}
+\sum_{\ell=1}^{p_{ic}}\alpha_{ic\ell}
\left(
\left|\frac{\epsilon_{ict-\ell}}{\sigma_{ict-\ell}}\right|
-\sqrt{\frac{2}{\pi}}
\right)\\
&+&\sum_{\ell=1}^{o_{ic}}\gamma_{ic\ell}
\frac{\epsilon_{ict-\ell}}{\sigma_{ict-\ell}}\\
&+&\sum_{\ell=1}^{q_{ic}}\beta_{ic\ell}
\ln(\sigma_{ict-\ell}^{2}).
\end{array}
\end{equation}

The conditional mean is specified with a district and crop specific intercept, $r_{ict}=\mu_{ic}+\epsilon_{ict}$, where $\mu_{ic}$ is the mean parameter and $\epsilon_{ict}$ is the innovation. The standardised innovation is $z_{ict}=\epsilon_{ict}/\sigma_{ict}$. The centring term $\sqrt{2/\pi}$ corresponds to the expected absolute value of a standard normal innovation. In the variance equation, $\omega_{ic}$ is the constant term, $\alpha_{ic\ell}$ captures the effect of the magnitude of past standardised shocks on current volatility, $\gamma_{ic\ell}$ measures the asymmetric response to positive and negative shocks, and $\beta_{ic\ell}$ represents volatility persistence. The term $\sigma_{ict}$ denotes the conditional standard deviation, and $(p_{ic},o_{ic},q_{ic})$ specify the lag orders of the model for district $i$ and crop $c$.

A separate EGARCH model is estimated for each district-crop series using its corresponding monthly log returns. No exogenous covariates are incorporated into the volatility specification, such that the conditional variance is inferred solely from the historical dynamics of prices within each district. To identify the appropriate lag structure, all 27 combinations of $(p_{ic},o_{ic},q_{ic})$, with each order ranging from one to three, are estimated and compared using the Akaike Information Criterion (AIC) for each district-crop series. The specification yielding the lowest AIC is selected as the preferred model for that series. The corresponding parameter estimates and model selection results are reported in Appendix~\ref{app:egarch}, Tables~\ref{tab:egarch-params-wheat} and~\ref{tab:egarch-params-soy}.


\subsection{Construction of Annual Volatility}
\label{subsec:arv}


The EGARCH estimation produces a monthly conditional variance for each
district-crop series. For uncorrelated returns, the variance of an aggregated return can be
obtained by summing the variances of the individual returns~\cite{zivot2009,alexanderstanescu2021}. Following this property, we construct an annual variance measure by summing the estimated monthly conditional
variances observed within each calendar year,

\begin{equation}
V_{icy}
=
\sum_{t \in \mathcal{T}_{icy}}
\hat{\sigma}_{ict}^{2},
\end{equation}

where $\mathcal{T}_{icy}$ denotes the set of observed monthly
time indices for district $i$ and crop $c$ in calendar year $y$, and
$\hat{\sigma}_{ict}^{2}$ denotes the estimated conditional
variance for monthly observation $t$, obtained from the EGARCH
model specified in Equation (2). The sample
includes district-years with between six and twelve observed months.
Consequently, $V_{icy}$ is the sum of the estimated variances over the
months available for that district-year, rather than a fixed twelve-month
total. Its value may therefore reflect both the monthly variances and the
number of months observed.

Annual crop price volatility is then defined as the square root of this
aggregated variance measure,

\begin{equation}
Volatility_{icy}
=
\sqrt{V_{icy}}.
\end{equation}

This gives an annual volatility measure in the same units as the underlying log
returns, which is then used as the dependent variable in the panel regression.


\subsubsection{Panel Regression Framework}

The second stage of the analysis examines whether district level socio-governance factors are associated with annual crop price volatility. The annual volatility estimates from the first stage are used as the dependent variable in a district level panel regression. The estimating equation is
\begin{equation}
\label{eq:panel}
\text{Volatility}_{icy}
=
\beta_{1c}\,\text{Irrigation}_{iy}
+
\beta_{2c}\,\text{Electricity}_{iy}
+
\beta_{3c}\,\text{Labour}_{iy}
+
a_{ic}
+
\lambda_{cy}
+
\epsilon_{icy},
\end{equation}
where $i = 1,\ldots,n$ denotes the districts, $c$ denotes the crops (wheat and soybean), and $y = 2006,\ldots,2020$ denotes the year. The coefficients $\beta_{1c}$, $\beta_{2c}$, and $\beta_{3c}$ are estimated separately for each crop. The term $a_{ic}$ captures district fixed effects for crop $c$, $\lambda_{cy}$ captures year fixed effects for crop $c$, and $\epsilon_{icy}$ is the error term. Because both district and year effects are included, the coefficients are estimated from variation remaining after accounting for both dimensions. They do not show comparisons between districts or changes within-districts over time. As Kropko and Kubinec~\cite{kropkoKubinec2020} discuss, a two-way fixed effects coefficient can combine cross-sectional and temporal comparisons, making its substantive interpretation less direct. The precise weighting depends on the panel structure, so we do not interpret these estimates as pure within-district relationships. We therefore interpret the coefficients as conditional associations.

District fixed effects control for time invariant characteristics such as geography, soil quality, long term market development, and historical production patterns that differ across districts but remain stable over time. Year fixed effects account for shocks that affect all districts in a given year, including national agricultural policies, macroeconomic conditions, and widespread weather patterns. The MSP is not included as a separate regressor. This follows directly from its structure as a national policy variable that does not vary across districts within a year. As a result, it is perfectly collinear with the year fixed effects, and its effect cannot be separately identified. Instead, the MSP is fully captured by the year effects, which reflects the fact that all districts face the same policy level in any given year. Section~\ref{subsec:msp-identification} discusses this identification issue in more detail and shows that specifications without year effects produce a significant MSP coefficient that reflects a shared time trend rather than a causal effect.

Standard errors are computed using the Driscoll-Kraay estimator~\cite{driscollkraay1998}, which is robust to heteroskedasticity, serial correlation, and cross-sectional dependence. This choice is guided by the diagnostic results in Section~\ref{sec:diagnostics}, which indicate strong cross-sectional correlation across districts. In this setting, conventional fixed effects standard errors would understate uncertainty, while the Driscoll-Kraay estimator provides more reliable inference.


\subsection{Treatment of the Minimum Support Price}
\label{subsec:msp-identification}

Annual MSP values for wheat and soybean for the period 2006 to 2020 were compiled from the Minimum Support Price archive provided by the Tamil Nadu Agricultural University (TNAU) Agritech Portal~\cite{TNAUMSP}. The portal provides year and season specific MSP values and links to the underlying reports of the Commission for Agricultural Costs and Prices.

Because the MSP is a national policy variable that does not vary across districts within a given year, it is absorbed by the year fixed effects in the two-way fixed effects specification and cannot be estimated separately. We therefore do not interpret the annual panel model as estimating an independent MSP association. For transparency, we also estimate pooled Ordinary Least Squares (OLS), Random Effects (RE), and one-way Fixed Effects (FE) specifications without year fixed effects. These supplementary models describe associations between MSP and volatility but do not isolate an independent policy effect.

In these alternative specifications, the MSP coefficient is positive and statistically significant for both wheat and soybean. However, these estimates cannot be interpreted as independent policy effects, as MSP and crop price volatility both show an upward trend over a period of time. The results from the pooled OLS, Random Effects, and one way Fixed Effects models are reported as supplementary evidence in Appendix~\ref{app:ols}, while the two-way fixed effects specification remains the main model. 


\subsection{Pre-Regression Diagnostics}
\label{sec:diagnostics}

Before estimating the panel regressions, two diagnostic checks are performed to assess the suitability of the empirical specification. First, the Pesaran CD test is used to assess cross-sectional dependence across districts~\cite{pesaran2015}. Second, the Correlated Random Effects (CRE) approach of Mundlak is used to assess the consistency of the Random Effects specification~\cite{mundlak1978,wooldridge2019}.

Table~\ref{tab:diagnostics} summarises the diagnostic tests used to evaluate the appropriate panel specification.

\begin{table}[htbp]
\caption{Pre-Regression Diagnostic Results\label{tab:diagnostics}}
\begin{tabular}{@{}llcc@{}}
\toprule
\textbf{Test} & \textbf{Null Hypothesis} & \textbf{Wheat} & \textbf{Soybean} \\
\colrule
CD test~\cite{pesaran2015} & Cross-sectional independence & $z = 43.55^{***}$ & $z = 48.05^{***}$ \\[0.4em]
Mundlak CRE~\cite{mundlak1978} & RE consistency & $F = 11.13^{***}$ & $F = 2.22^{\dagger}$ \\
\colrule
\textit{Preferred specification} & & Two-way FE & Two-way FE \\
\botrule
\end{tabular}
\vspace{4pt}
\begin{minipage}{\linewidth}\footnotesize
$^{***} p < 0.001$; $^{\dagger} p < 0.10$. The CD test strongly rejects cross-sectional independence for both crops. The Mundlak CRE test rejects the Random Effects specification for wheat and provides weaker evidence against Random Effects for soybean. For consistency and comparability across crops, the main analysis reports two-way Fixed Effects models with Driscoll-Kraay standard errors.
\end{minipage}
\end{table}


\subsubsection{Cross-Sectional Dependence}
\label{subsec:diag-cd}

The Pesaran CD test yields $z = 43.55$ ($p < 0.001$) for wheat and $z = 48.05$ ($p < 0.001$) for soybean~\cite{pesaran2015}. The null hypothesis of cross-sectional independence is therefore rejected for both crops, indicating substantial correlation in annual crop price volatility across districts.

The CD test does not identify the specific sources of this dependence. Conventional panel standard errors assume independence across cross-sectional units and may therefore underestimate sampling uncertainty in the presence of common shocks. Given the presence of cross-sectional correlation, the fixed effects models are estimated using Driscoll-Kraay standard errors, which are robust to heteroskedasticity, serial correlation, and cross-sectional dependence~\cite{driscollkraay1998}.


\subsubsection{Fixed versus Random Effects}
For wheat, the Mundlak Correlated Random Effects (CRE) test yields $F = 11.13$ ($p < 0.001$), rejecting the null hypothesis that the district specific effects are uncorrelated with the explanatory variables. This provides evidence against the consistency of the Random Effects specification and supports the use of Fixed Effects for the district specific component of the model~\cite{mundlak1978,wooldridge2019}.

For soybean, the test yields $F = 2.22$ ($p = 0.085$), providing weaker evidence against the Random Effects specification. The null hypothesis is not rejected at the 5 percent level. Nevertheless, we keep the two-way Fixed Effects specification for both crops to maintain a common empirical framework and facilitate direct comparison of the estimated socio-governance relationships across crops.

Taken together with the cross-sectional dependence results, these diagnostics motivate the use of two-way Fixed Effects models with Driscoll-Kraay standard errors as the primary specification.


\subsection{Nowcasting Agricultural Prices}
\label{subsec:nowcast}

The annual panel analysis and the nowcasting exercise serve different purposes. The main inferential analysis uses annual district level measures of crop price volatility to examine the association between socio-governance conditions and price volatility. The nowcasting exercise is a separate monthly predictive analysis that assesses short term price predictability for wheat and soybean. It does not directly evaluate the role of the socio-governance indicators. Instead, it provides a complementary assessment of the short term price dynamics of the two crops under alternative information sets, including recent price history, seasonal effects, and the Minimum Support Price (MSP).

The monthly price panel used for this exercise is separate from the January 2006--December 2020 sample used to construct annual volatility. It covers January 2015--December 2024 and is used only for the monthly prediction exercise.

Rather than forecasting prices over the long term, we focus on one month ahead predictions using information available up to the prediction period. Following the nowcasting framework of Giannone \textit{et al.}~\cite{giannone2008}, district level monthly modal prices are modelled using a panel autoregressive specification with district fixed effects. Pooling information across districts improves estimation efficiency while allowing each district to retain its own baseline price level.

The estimating equation is

\begin{equation}
\label{eq:nowcast}
P_{ict}
=
a_{ic}
+
\delta_{cm(t)}
+
\phi_{1c} P_{ict-1}
+
\phi_{2c} P_{ict-2}
+
\theta_c \, MSP_{ct}
+
\epsilon_{ict},
\end{equation}

where $a_{ic}$ denotes district fixed effects for crop $c$, $\delta_{cm(t)}$ represents the month-of-year fixed effect for calendar month $m(t)$ corresponding to monthly observation $t$, and $P_{ict-1}$ and $P_{ict-2}$ are the first and second lags of the modal price. The term $MSP_{ct}$ denotes the annual Minimum Support Price for crop $c$ assigned to the monthly observation in period $t$, and $\epsilon_{ict}$ is the error term. The autoregressive coefficients and the MSP coefficient are estimated separately for each crop. Month fixed effects are retained for wheat to account for its seasonal production cycle. For soybean, they do not improve predictive performance and are therefore excluded from the preferred specification.

Five alternative model specifications are estimated for each crop, ranging from a simple autoregressive model with district fixed effects to the full specification given in Equation~\eqref{eq:nowcast}. Models are estimated using data from January 2015 through December 2023, and their predictive performance is compared using observations from January to December 2024. Since the 2024 results are also used to identify the best-performing specification for each crop, this comparison period does not provide an independent final test of the selected models.

All predictions are generated one month ahead using only information available before the prediction month. This design is intended to assess short term predictive performance rather than long term forecasting. Given that the MSP varies over time but is common across districts, its inclusion is assessed based on improvements in out-of-sample predictive performance rather than interpreted as identifying an independent causal effect. Forecast performance is evaluated using Root Mean Squared Error (RMSE), Mean Absolute Error (MAE), Mean Absolute Percentage Error (MAPE), Directional Accuracy, Theil's $U$ statistic, forecast bias, and 95 percent prediction interval coverage.

\section{Results}
\label{sec:results}

\subsection{Governance Effects on Price Volatility}

Table~\ref{tab:mainreg} reports the two-way fixed effects estimates with
Driscoll-Kraay standard errors~\cite{driscollkraay1998}, which constitute our preferred specification. The complete set of pooled OLS, Random Effects, one-way Fixed Effects, and two-way Fixed Effects estimates, with and without Driscoll-Kraay standard errors, is reported in Appendix~\ref{app:ols}.

\begin{table}[htbp]
\caption{Effects of Socio-Governance Variables on Annual Crop Price Volatility\label{tab:mainreg}}
\begin{tabular}{lcc}
\toprule
\textbf{Variable} & \textbf{Wheat} & \textbf{Soybean} \\
\colrule
Net irrigated area        & 2.194e-04$^{***}$ & $-$1.004e-04 \\
                           & (5.824e-05)        & (7.968e-05) \\
                           & [$p=0.0002$]        & [$p=0.2083$] \\
Per-capita electricity consumption & 7.280e-05$^{***}$  & $-$1.041e-04$^{***}$ \\
                           & (2.353e-05)        & (2.093e-05) \\
                           & [$p=0.0021$]        & [$p<0.0001$] \\
Agricultural labour        & $-$9.444e-05$^{**}$ & 2.034e-04$^{***}$ \\
                           & (3.877e-05)        & (6.342e-05) \\
                           & [$p=0.0152$]        & [$p=0.0014$] \\
MSP                        & n.a. & n.a. \\
\colrule
District FE  & Yes  & Yes \\
Year FE      & Yes  & Yes \\
$R^2$        & 0.031 & 0.024 \\
$N$          & 602  & 538  \\
\botrule
\end{tabular}
\vspace{4pt}
\begin{minipage}{\linewidth}\footnotesize
$^{***} p < 0.01$; $^{**} p < 0.05$; $^{\dagger} p < 0.10$.
Driscoll-Kraay standard errors are reported in parentheses and exact $p$-values in brackets.
MSP is perfectly collinear with the year fixed effects and is therefore not identified.
$R^2$ reports the within-$R^2$ from the two-way fixed effects specification.
\end{minipage}
\end{table}

The results indicate that socio-governance factors are associated with annual crop price volatility, although the relationships differ across the two crops. For wheat, all three governance variables are statistically significant. Net irrigated area and per-capita electricity consumption are positively associated with volatility, while agricultural labour is negatively associated with volatility. For soybean, per-capita electricity consumption and agricultural labour are statistically significant, whereas net irrigated area is not. The signs of the significant coefficients also differ across crops, indicating that similar socio-governance variables are associated with price volatility in different ways.

The explanatory variables are measured in different units; therefore, their estimated coefficients are not directly comparable in terms of magnitude. To assess the relative size of these associations, we standardise the coefficients using the variation that remains after accounting for district and year fixed effects. Following Mummolo and Peterson~\cite{mummolo2018}, we multiply each estimated coefficient by the standard deviation of its corresponding residualised explanatory variable and divide it by the residualised standard deviation of annual crop price volatility. This expresses the estimated associations on a common scale, making their magnitudes easier to compare. The resulting two-way fixed effects residual standard deviations are reported in Table~\ref{tab:withinsd}.

For wheat, the standard deviation of net irrigated area after accounting for district and year fixed effects is 37.67 thousand hectares. Multiplying this by the estimated coefficient of $2.1941\times10^{-4}$ gives an associated change of approximately 0.0083 volatility units. The corresponding residualised standard deviation of wheat volatility is 0.0541. Dividing the estimated change by this value gives a standardised association of approximately 0.15. In other words, a one standard deviation difference in the residualised irrigation measure is associated with a 0.15 standard deviation difference in residualised wheat volatility, conditional on the other explanatory variables in the model. This does not represent a 15 percent increase in volatility or imply a causal effect. For per-capita electricity consumption, the corresponding residual standard deviation is 80.40 kWh per capita. The estimated coefficient implies an associated increase of approximately 0.0059 volatility units, equivalent to 0.11 standard deviations of residualised wheat volatility. Agricultural labour has a residual standard deviation of 34.39 thousand persons, corresponding to an associated decrease of approximately 0.0032 volatility units, or 0.06 standard deviations.

For soybean, the residual standard deviation of net irrigated area is 38.27 thousand hectares. The estimated coefficient implies an associated decrease of approximately 0.0038 volatility units, equivalent to 0.05 standard deviations of residualised soybean volatility. However, this association is not statistically significant ($p=0.2083$), so there is insufficient evidence of a relationship between net irrigated area and soybean volatility in the estimated model. Per-capita electricity consumption has a residual standard deviation of 82.53 kWh per capita and is associated with a decrease of approximately 0.0086 volatility units, or 0.12 standard deviations of residualised soybean volatility. Agricultural labour has a residual standard deviation of 34.61 thousand persons and is associated with an increase of approximately 0.0070 volatility units, or 0.10 standard deviations.

Taken together, the standardised associations range from approximately 0.05 to 0.15 standard deviations in absolute magnitude. These values put variables measured in different units on a common scale and provide a sense of the relative magnitude of their estimated associations. The results also show differences in the estimated relationships across crops. For wheat, irrigation and per-capita electricity consumption are positively associated with annual volatility, while agricultural labour is negatively associated with it. For soybean, per-capita electricity consumption is negatively associated with volatility and agricultural labour is positively associated with it, while the association with net irrigated area is not statistically significant. These differences suggest that the estimated relationships between local socio-economic conditions and price volatility vary across the two crops. However, separate crop-specific estimates do not establish by themselves that the coefficients differ statistically between wheat and soybean.

The within-$R^2$ is 0.031 for wheat and 0.024 for soybean. These values indicate that the included socio-governance variables explain only a small share of the remaining variation in annual crop price volatility within the two-way fixed effects specifications. The unexplained variation may reflect other influences operating at the district, national, and international levels, including weather conditions, pest outbreaks, storage and transport constraints, and broader commodity market conditions.

The results should be interpreted as conditional associations rather than causal effects. In particular, the agricultural labour series is constructed using district-specific compound annual growth rates derived from the 2001 and 2011 Census observations. Values for 2002–2010 are obtained through geometric interpolation, while those for 2012–2020 are extrapolated using the same growth rates. Consequently, apart from the 2011 Census observation, the series follows an assumed constant district-specific growth trajectory rather than independently observed annual changes in agricultural employment. The dependent variable is also an estimated measure of annual volatility derived from the first-stage EGARCH models. In addition, the two-way fixed effects specification does not account for all possible unobserved factors that vary across districts and over time. The robustness analyses in Section~\ref{sec:results} examine the sensitivity of the estimated relationships to reporting intensity, the exclusion of constructed regressors, and the inclusion of unobserved common factors through an alternative specification.

\subsection{Post-Estimation Cross-Sectional Dependence}
\label{subsec:postcd}

After estimating the two-way fixed effects model, we reapply the Pesaran~\cite{pesaran2015} CD test to the residuals. This allows us to assess whether the strong cross-sectional dependence observed before estimation (Section~\ref{subsec:diag-cd}) remains after accounting for district and year effects.

For wheat, there is no statistically significant evidence of residual
cross-sectional dependence. The CD statistic declines from $z = 43.55$ before
estimation to $z = 1.11$ ($p = 0.27$). This suggests that the common variation
in wheat price volatility is substantially accounted for by the two-way fixed
effects specification.

For soybean, cross-sectional dependence is reduced but not fully removed. The
CD statistic falls from $z = 48.05$ to $z = 2.67$ ($p = 0.0075$) and remains
statistically significant. This indicates that soybean price volatility continues
to exhibit common movements across districts after accounting for district and
year effects, as well as the included socio-governance variables. The persistence
The persistence of this dependence suggests that additional common factors may remain
unaccounted for. Exposure to broader commodity market conditions, including
international price movements, is one possible explanation~\cite{gilbertmorgan2010},
but the CD test does not identify the source of the remaining dependence. Year fixed
effects account for shocks shared across districts within a given year, but they do not
allow districts to respond differently to unobserved common factors.

While Driscoll-Kraay standard errors account for cross-sectional dependence in
statistical inference, they do not eliminate potential bias arising from omitted
common factors~\cite{driscollkraay1998}. The residual dependence observed
for soybean is therefore consistent with this limitation. To assess the robustness of the results, Section~\ref{subsec:robustness} re-estimates the soybean model using an approach that allows for heterogeneous responses to unobserved common factors.

\subsection{Robustness Checks}
\label{subsec:robustness}

Three robustness checks are conducted to examine whether the main results are
sensitive to data completeness, interpolation, or unobserved common factors.

\textbf{Reporting intensity:} Annual volatility is calculated using between 6 and
12 months of data, and districts with weaker infrastructure may have less complete reporting. To assess whether reporting intensity is associated with the results, we include the number of reporting months as an additional control. The governance coefficients remain similar for both crops, and the reporting variable itself is not statistically significant at the 5 percent level (wheat $p = 0.063$, soybean $p = 0.66$). This check does not, however, make annual measures based on different numbers of months fully comparable, since the annual variance is calculated by summing the available monthly variances.

\textbf{Constructed regressors:} The agricultural labour series is generated through geometric interpolation for 2002--2010 and extrapolation for 2012--2020, using each district's growth rate between the 2001 and 2011 Census observations. This procedure may smooth the series and impose a mechanical district-specific growth path. We therefore re-estimate the model excluding agricultural labour and per-capita electricity consumption, retaining only net irrigated area. This check assesses whether the irrigation result depends on the inclusion of the constructed regressors. For wheat, the irrigation coefficient changes only slightly and remains statistically significant ($1.815 \times 10^{-4}$, $p = 0.0023$). For soybean, irrigation remains statistically insignificant ($p = 0.77$). The wheat irrigation association therefore remains statistically significant and similar in magnitude when the interpolated controls are excluded. In contrast, the estimates for electricity and labour necessarily depend on interpolated data and should be interpreted with caution.

\textbf{Common correlated effects:} The residual diagnostics in
Section~\ref{subsec:postcd} indicate that cross-sectional dependence remains for
soybean. To account for this, we re-estimate the soybean model using the pooled
Common Correlated Effects (CCE) estimator~\cite{pesaran2006}, which allows
for unobserved common factors with heterogeneous effects across districts.
Districts with very short time series are excluded, leaving 39 districts and 529
observations. The CCE results show that per-capita electricity consumption remains negatively
associated with volatility and statistically significant
($-7.375 \times 10^{-4}$, $p = 0.0018$). The negative sign and statistical
significance are consistent with the main specification, but the absolute CCE
coefficient is about seven times larger than the two-way fixed effects estimate
($-1.041 \times 10^{-4}$). The CCE model also uses a reduced sample of 39
districts and 529 observations, so the two magnitudes are not directly comparable. In contrast, the agricultural labour coefficient becomes small and statistically insignificant ($p = 0.95$), while irrigation remains insignificant. These results indicate that the labour association is not stable to the inclusion of unobserved common factors. For electricity consumption, the negative association remains statistically significant, although its estimated magnitude is substantially larger in the CCE model. Residual cross-sectional dependence remains statistically significant even after CCE estimation ($z = 3.88$, $p = 0.0001$). This indicates that some common dependence remains unaccounted for even after the CCE adjustment. Given the relatively short time dimension of the panel, these results should be interpreted with some caution~\cite{pesaran2006}. An interactive fixed effects framework, such as that discussed by Phillips and Williams~\cite{phillipswilliams2024}, provides a useful direction for future
work.

Overall, the robustness checks provide stronger support for the wheat irrigation
association and for a negative association between per-capita electricity
consumption and soybean volatility. The direction and statistical significance of
the soybean electricity coefficient persist under CCE, although its magnitude is
substantially larger and is estimated on a reduced sample. The evidence for
agricultural labour is less stable. The robustness results should therefore be interpreted as evidence on the sensitivity of the estimated associations to alternative specifications rather than as establishing causal effects.

\subsection{Nowcasting Results}

Table~\ref{tab:nowcast} compares the performance of the five candidate models during 2024, which is separate from the 2015--2023 estimation period but is also used to identify the best-performing specification for each crop.

\begin{table}[htbp]
\caption{Nowcasting Model Comparison: Performance on the 2024 Comparison Period\label{tab:nowcast}}
\resizebox{\textwidth}{!}{\begin{tabular}{llccccccc}
\toprule
\textbf{Model} & \textbf{Specification} & \textbf{RMSE (in)} & \textbf{RMSE (2024)} & \textbf{MAE} & \textbf{MAPE} & \textbf{Dir.\ Acc.} & \textbf{Theil $U$} & \textbf{PI Cov.} \\
\colrule
\multicolumn{9}{l}{\textit{Panel A: Wheat}} \\[0.2em]
M1 & AR(1) + District FE                       & 84.4 & 91.7 & 73.3 & 2.9\% & 28.5\% & 1.045 & 94.7\% \\
M2 & AR(2) + District FE                       & 84.2 & 93.5 & 75.0 & 3.0\% & 28.2\% & 1.066 & 94.8\% \\
M3 & AR(2) + District FE + MSP                 & 82.9 & 91.6 & 72.4 & 2.9\% & 46.5\% & 1.044 & 94.5\% \\
M4 & AR(2) + District FE + Month FE            & 77.3 & 85.3 & 66.6 & 2.7\% & 66.0\% & 0.973 & 94.8\% \\
\textbf{M5} & \textbf{AR(2) + District FE + Month FE + MSP} & \textbf{75.9} & \textbf{82.4} & \textbf{63.8} & \textbf{2.5\%} & \textbf{65.0\%} & \textbf{0.939} & \textbf{95.2\%} \\
\colrule
\multicolumn{9}{l}{\textit{Panel B: Soybean}} \\[0.2em]
M1 & AR(1) + District FE                       & 414.9 & 160.2 & 128.8 & 3.1\% & 64.5\% & 0.966 & 100\% \\
\textbf{M2} & \textbf{AR(2) + District FE}     & \textbf{412.3} & \textbf{158.9} & \textbf{125.1} & \textbf{3.0\%} & \textbf{62.4\%} & \textbf{0.958} & \textbf{100\%} \\
M3 & AR(2) + District FE + MSP                 & 405.8 & 255.8 & 221.5 & 5.3\% & 35.7\% & 1.542 & 100\% \\
M4 & AR(2) + District FE + Month FE            & 383.7 & 234.2 & 171.7 & 4.1\% & 40.2\% & 1.412 & 99.8\% \\
M5 & AR(2) + District FE + Month FE + MSP      & 378.7 & 288.7 & 253.3 & 6.0\% & 35.0\% & 1.741 & 99.8\% \\
\botrule
\end{tabular}}
\vspace{4pt}
\begin{minipage}{\linewidth}\footnotesize
\textit{Note:} RMSE and MAE are reported in Rs per quintal. Dir.\ Acc.\ is the proportion of months in which the model correctly predicts the direction of price change. Theil's $U$ values below 1 indicate that the model outperforms a naïve random walk forecast. Prediction Interval Coverage (PI Cov.) is the proportion of observed 2024 prices that fall within the approximate 95\% residual-based prediction band. Bold rows indicate the best-performing candidate on the 2024 comparison period based on the forecast error measures. M5 performs best for wheat and M2 for soybean. Because this same period is used to identify the best-performing candidate, the reported results should not be treated as an independent final test. The estimation period is January 2015 to December 2023.
\end{minipage}
\end{table}  

The nowcasting exercise provides a complementary assessment of short-term price
predictability for wheat and soybean. As shown in Table~\ref{tab:nowcast}, the
preferred specification differs across the two crops.

For wheat, Model~M5 has the lowest RMSE, MAE, MAPE, and Theil's
$U$ among the five specifications. The model includes two autoregressive lags,
district fixed effects, month fixed effects, and the MSP, and achieves an
RMSE of Rs~82 per quintal during the 2024 comparison period. The addition
of month fixed effects produces a substantial improvement in predictive
performance, with RMSE declining from Rs~93.5 in M2 to Rs~85.3 in M4. Adding
the MSP to the specification with month fixed effects further reduces RMSE from
Rs~85.3 in M4 to Rs~82.4 in M5. However, this comparison is interpreted only in
terms of prediction performance during the 2024 comparison period and does not establish an
independent effect of MSP. To assess whether the improvement associated with MSP
could simply reflect a common time trend, we estimate an alternative
specification replacing MSP with a continuous monthly time trend. The time trend
model performs worse than both M4 and M5 on the 2024 comparison period, with an
RMSE of Rs~86.6, compared with Rs~85.3 for M4 and Rs~82.4 for M5. Thus, the
predictive improvement associated with including MSP is not replicated by a
simple linear time trend. This comparison does not establish a causal role for MSP or show that it stabilises prices. It indicates only that, in this 2024 comparison period and specification, MSP provides predictive information beyond the simple linear time trend considered here. Prediction interval coverage for M5 is 95.2\%, close
to the nominal 95\% level for the residual-based prediction band.

For soybean, Model~M2 performs best on the forecast error measures during the 2024 comparison period. This
specification includes two autoregressive lags and district fixed effects and
achieves an RMSE of Rs~159 per quintal. Adding the MSP substantially worsens
predictive performance, with RMSE increasing from Rs~158.9 in M2 to Rs~255.8
in M3. Adding month fixed effects also reduces predictive performance relative
to M2, with RMSE increasing to Rs~234.2 in M4, while the full specification with
month fixed effects and MSP produces an RMSE of Rs~288.7 in M5. These results indicate that, during the 2024 comparison period, recent price dynamics and district-specific price levels provide more accurate predictions than specifications that additionally include the MSP or month fixed effects. They do not establish that MSP has no price-stabilising role; they show that it does not improve predictions in the soybean specification examined here. Since the 2024 period is also used to identify the best-performing model, these results should be treated as a comparison of candidate specifications rather than an independent evaluation of future predictive performance.
Prediction interval coverage is 100\% for M1, M2, and M3, meaning that all
observed 2024 prices fall within the approximate 95\% residual-based prediction
bands. This high coverage should be interpreted together with the width of the
prediction bands rather than as evidence of perfect calibration.

\begin{figure}[htbp]
\centering
\includegraphics[width=0.8\textwidth]{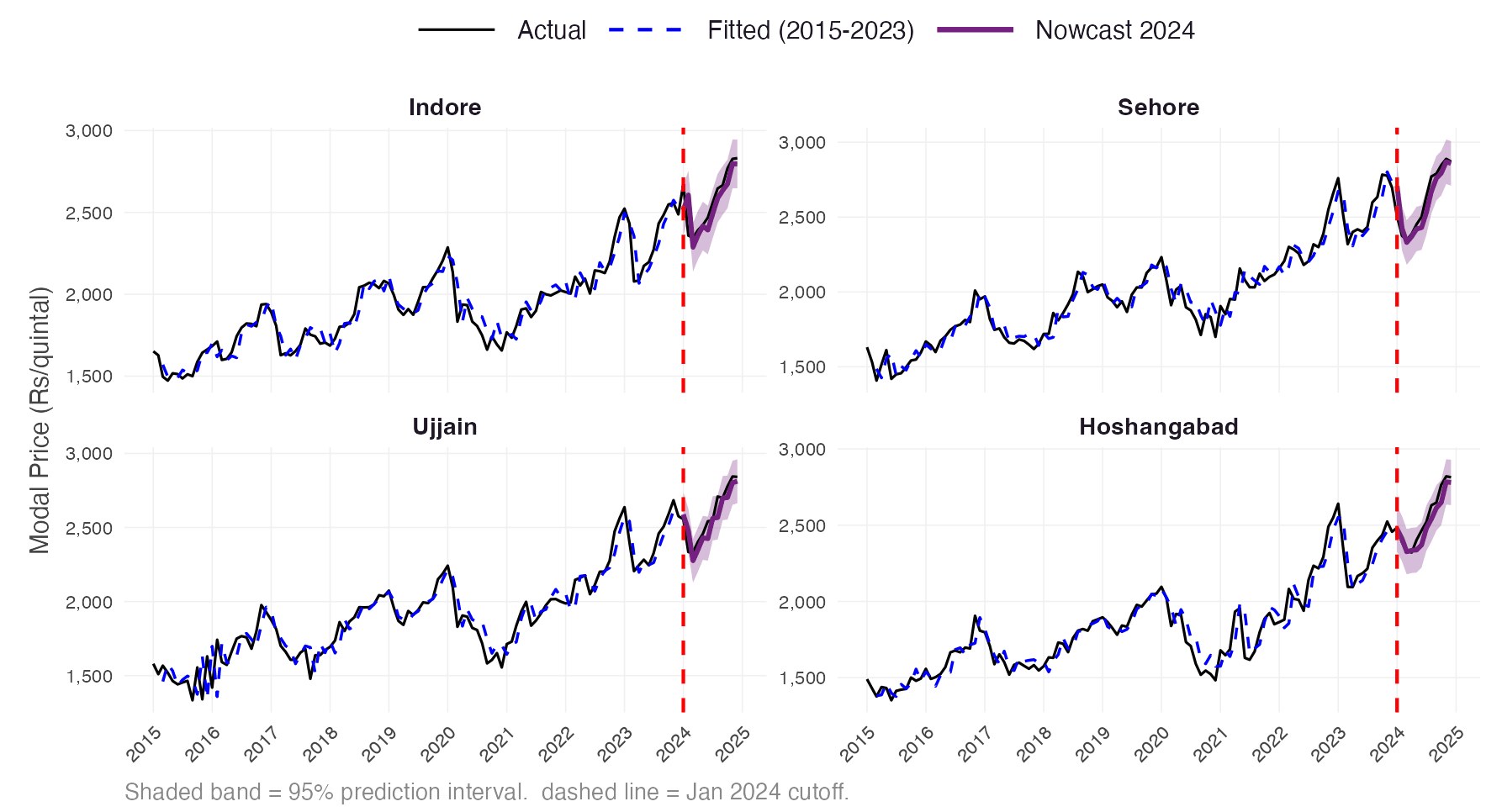}
\includegraphics[width=0.8\textwidth]{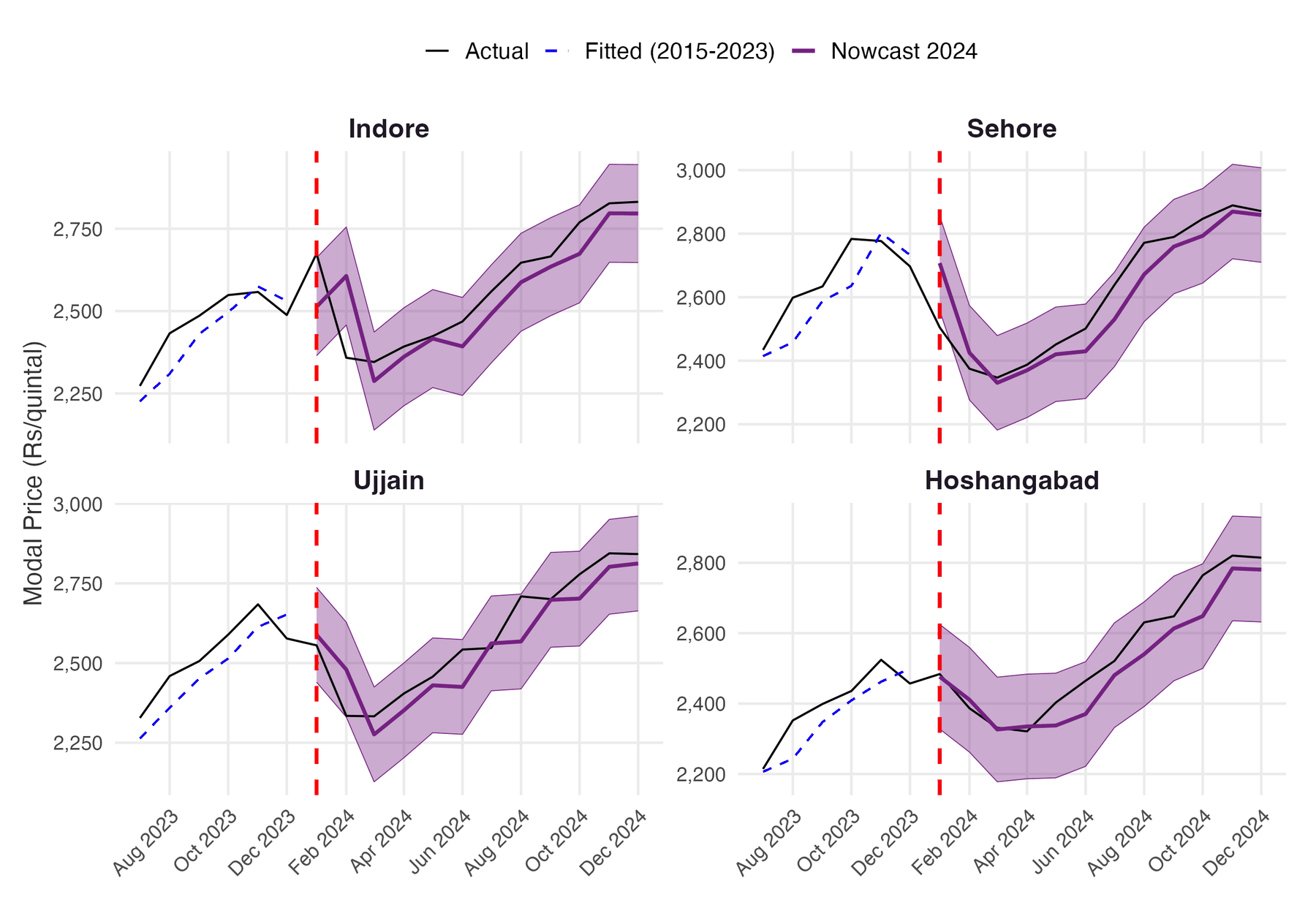}
\caption{Wheat price nowcasting for four Madhya Pradesh districts
(Indore, Sehore, Ujjain, and Hoshangabad) using the preferred specification,
Model M5 (AR(2) with MSP, district fixed effects, and month fixed effects).
The upper panels show the full 2015-2024 series, while the lower panels
provide a zoomed view from July 2023 onward. The black line shows observed
monthly modal prices, the blue dashed line shows in-sample fitted values
for 2015-2023, and the purple line shows the one month ahead nowcasts for
2024. The shaded region represents the approximate 95\% residual-based
prediction band, and the red dotted vertical line marks the January 2024
forecast cutoff.}
\label{fig:nowcast-wheat}
\end{figure}

\begin{figure}[htbp]
\centering
\includegraphics[width=0.8\textwidth]{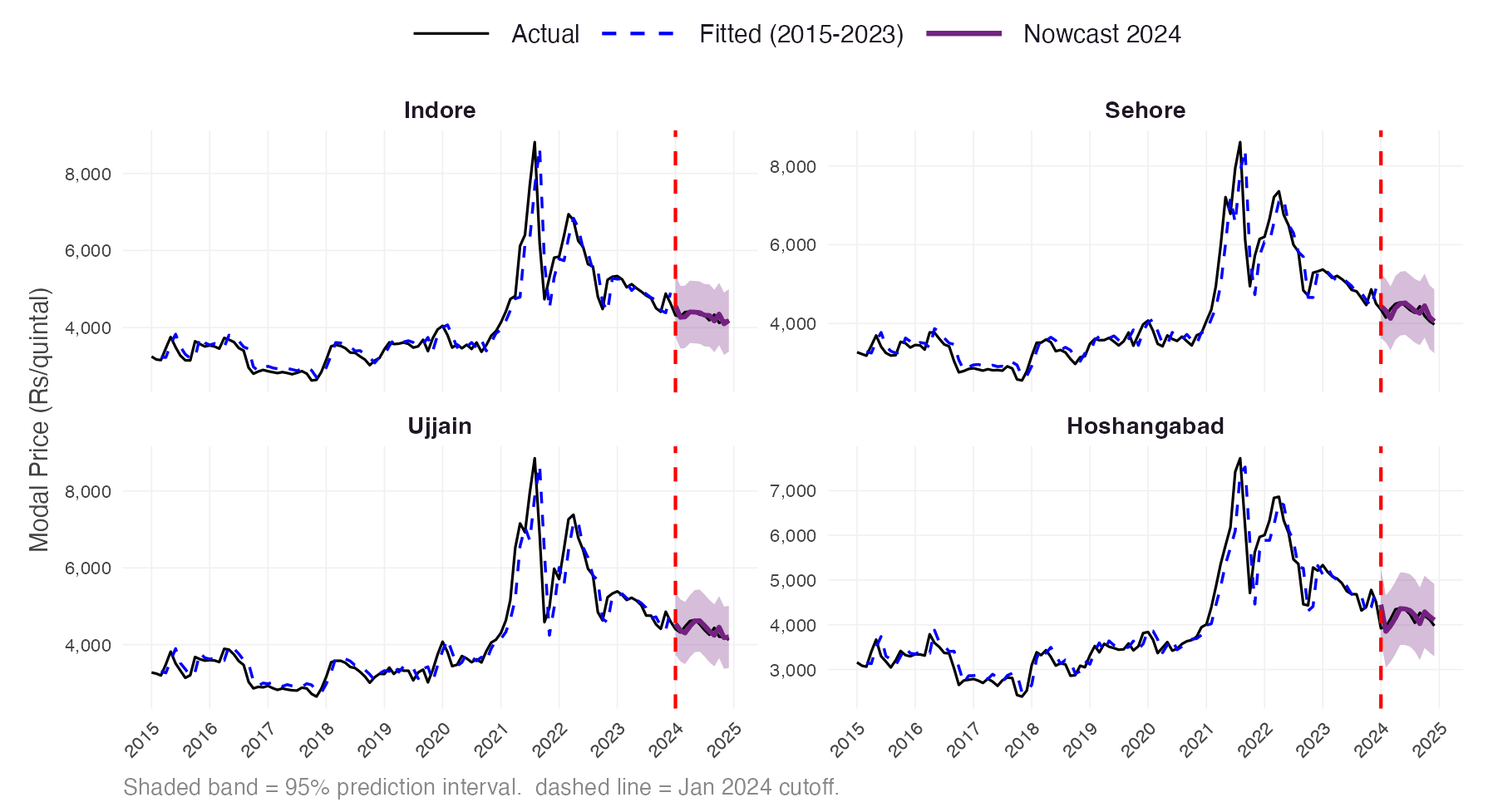}
\includegraphics[width=0.8\textwidth]{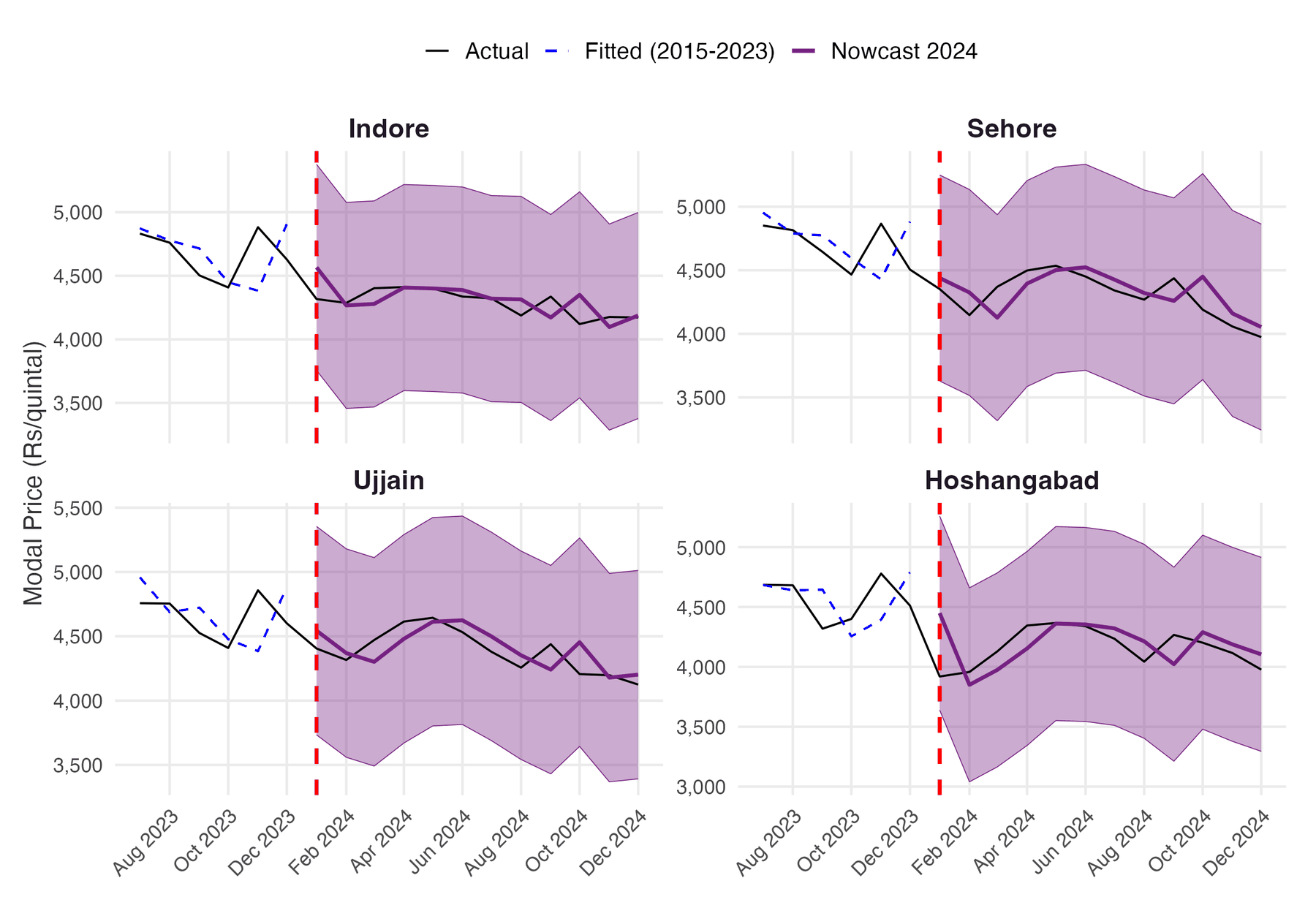}
\caption{Soybean price nowcasting for four Madhya Pradesh
districts (Indore, Sehore, Ujjain, and Hoshangabad) using the preferred
specification, Model M2 (AR(2) with district fixed effects). The upper panels
show the full 2015-2024 series, while the lower panels provide a zoomed view
from July 2023 onward. The black line shows observed monthly modal prices,
the blue dashed line shows in-sample fitted values for 2015-2023, and the
purple line shows the one month ahead nowcasts for 2024. The shaded region
represents the approximate 95\% residual-based prediction band, and the red
dotted vertical line marks the January 2024 forecast cutoff.}
\label{fig:nowcast-soy}
\end{figure}

\begin{figure}[htbp]
\centering
\includegraphics[width=\textwidth]{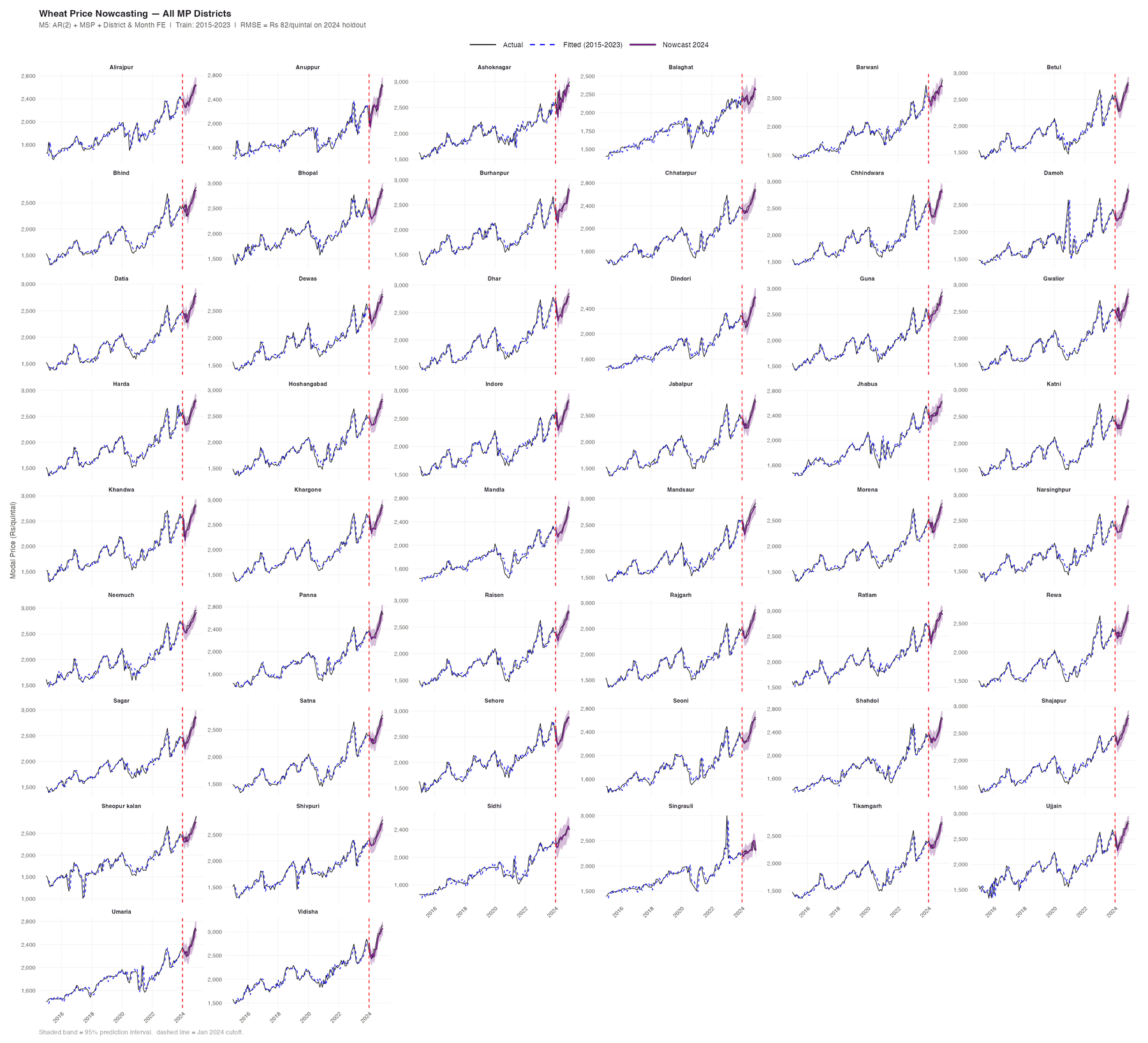}
\caption{Wheat price nowcasting, all districts (model M5).}
\label{fig:nowcast-all-wheat}
\end{figure}

\begin{figure}[htbp]
\centering
\includegraphics[width=\textwidth]{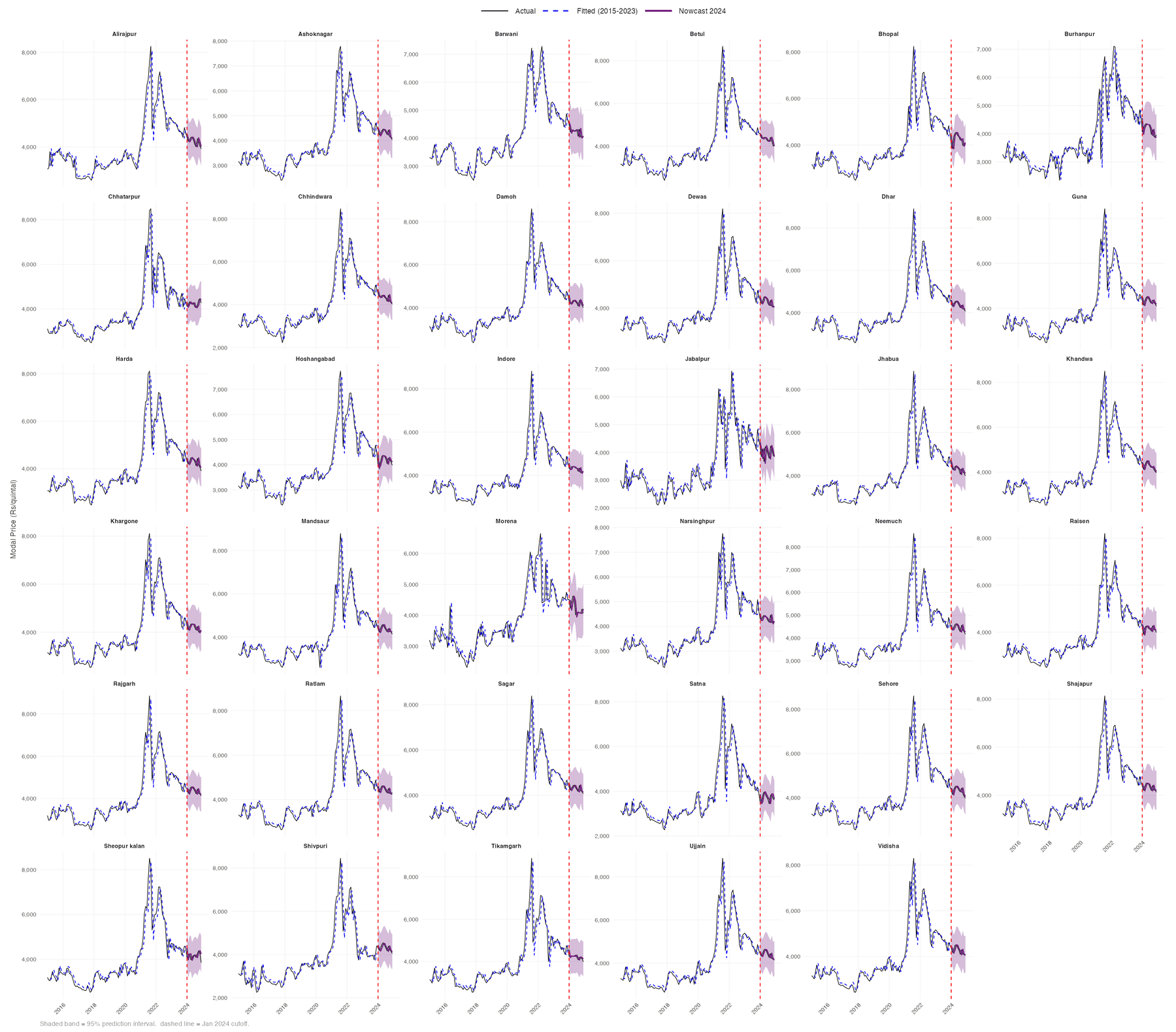}
\caption{Soybean price nowcasting, all districts (model M2).}
\label{fig:nowcast-all-soy}
\end{figure}

Figures~\ref{fig:nowcast-wheat} and \ref{fig:nowcast-soy} illustrate the
preferred forecasting models for four representative districts of each crop.
The fitted values closely follow the observed prices during the estimation
period, while the one month ahead forecasts generally remain within the
approximate 95\% prediction intervals throughout 2024. Figures~\ref{fig:nowcast-all-wheat}
and~\ref{fig:nowcast-all-soy} show the corresponding results for all districts
in the wheat and soybean samples, respectively, using the preferred
specification for each crop (M5 for wheat and M2 for soybean).

\FloatBarrier
\section{Discussion}
\label{sec:discussion}

\subsection{Wheat}

The wheat results suggest that district level socio-governance factors are associated with annual crop price volatility, although their contribution is relatively modest. In the preferred two-way fixed effects specification, net irrigated area, per-capita electricity consumption, and agricultural labour are all statistically significant. However, once district specific characteristics and common year effects are taken into account, the estimated magnitudes are small. A one standard deviation increase in irrigation, per-capita electricity consumption, and agricultural labour is associated with changes in wheat volatility of approximately 0.15, 0.11, and 0.06 standard deviations, respectively (Section~\ref{sec:results}). These standardised associations indicate that local socio-governance conditions explain only a limited share of the year to year variation in wheat price volatility.

The broader institutional context helps place these findings in perspective. Government procurement is more extensive for wheat than for many other crops, and previous research has shown that procurement affects how effectively MSP supports prices~\cite{chand2003}. Two results are relevant here. First, the post-estimation CD test finds no statistically significant residual cross-sectional dependence after district and year effects are included (Section~\ref{subsec:postcd}). This shows that little residual co-movement remains in the wheat sample, but it does not identify national institutions as its source. Second, the wheat specification that includes MSP performs better than the comparable specification without MSP during the 2024 prediction comparison. The alternative time trend specification performs less well, but this comparison does not establish a causal or price stabilising role for MSP. Since 2024 is also used to compare the candidate models, the result are treated as evidence about predictive performance in this period rather than as an independent test of future performance.

The positive associations between irrigation and per-capita electricity consumption and wheat volatility are less straightforward to interpret, while agricultural labour is negatively associated with volatility. At first glance, one might expect improvements in agricultural infrastructure to be associated with more stable prices rather than greater volatility. One possible explanation is that districts experiencing improvements in irrigation or per-capita electricity consumption are also undergoing broader changes in agricultural production and marketing. These changes could include shifts in cropping patterns, greater use of modern inputs, or increased participation in markets. During such periods of adjustment, short term price fluctuations may increase even if the long run effect of these investments is stabilizing. Another possibility is that the estimates are influenced by measurement issues. Per-capita electricity consumption is a district wide proxy rather than a direct measure of agricultural electricity use, while the agricultural labour series is constructed from Census observations using geometric interpolation and extrapolation. The dependent variable is also derived from an EGARCH volatility model. The available data do not allow for these alternative explanations to be distinguished.

In the robustness analysis, the irrigation coefficient remains statistically significant and similar in magnitude even after excluding the interpolated electricity and labour variables (Section~\ref{subsec:robustness}). This suggests that the irrigation association is not particularly sensitive to the inclusion of these interpolated controls. By contrast, the estimates for per-capita electricity consumption and agricultural labour should be interpreted more cautiously because these variables rely on interpolated measures. In particular, the negative association between agricultural labour and wheat volatility is not, by itself, evidence of a specific underlying mechanism and would require additional data to investigate further.

Overall, the results indicate that local socio-governance conditions are associated with wheat price volatility, but their contribution is relatively small compared with the broader factors that affect all districts. The two-way fixed effects specification accounts for common annual shocks, while the remaining district level associations are modest in size. These findings therefore suggest that socio-governance conditions are one part of the explanation for wheat price volatility, but they do not by themselves account for the substantial year to year variation observed across markets.

\subsection{Soybean}
The results for soybean indicate a more limited role for district level socio-governance conditions compared to wheat. Among the governance variables, per-capita electricity consumption shows the most stable association with volatility. It is negatively associated with annual crop price volatility in the preferred specification and remains statistically significant under the Common Correlated Effects (CCE) estimator (Section~\ref{subsec:robustness}). In contrast, the agricultural labour coefficient loses significance once unobserved common factors are accounted for, suggesting that this association is not robust. Net irrigated area is not significantly associated with soybean volatility in the main specification or in the robustness analyses.

Several results suggest that factors beyond the district-level variables included in the model may also matter for soybean prices. Unlike wheat, cross-sectional dependence remains after the district and year effects are included and also persists after the CCE adjustment (Sections~\ref{subsec:postcd} and~\ref{subsec:robustness}). The nowcasting comparison shows that including MSP does not improve prediction for soybean during the 2024 comparison period. These findings are consistent with the possibility that broader market conditions matter for soybean prices. Soybean prices are closely linked to international oilseed markets, and domestic prices may also respond to global demand, trade flows, and competing edible oils~\cite{gilbertmorgan2010}. However, the residual dependence tests do not identify these factors as its source, and the predictive result does not show that MSP has no price-stabilising role.

The robustness checks further clarify the sensitivity of the estimated relationships. Per-capita electricity consumption remains negatively associated with soybean volatility and statistically significant under the CCE estimator, although the estimated coefficient is substantially larger and is based on a reduced sample. By contrast, the agricultural labour association is no longer statistically significant once unobserved common factors are accounted for. This suggests that the baseline labour association may partly reflect shared influences rather than a distinct district-level relationship.

Overall, the soybean results indicate that district level socio-governance conditions are only one part of a broader set of factors influencing price volatility. Local conditions may matter, but the persistence of cross-sectional dependence after the CCE adjustment suggests that other common influences remain important. This means that reduction in price volatility in soybean markets may require attention to factors operating beyond the district level, in addition to local infrastructure and development conditions. Domestic production conditions may add to these challenges. Evidence from the Malwa plateau districts of Dewas, Indore, and Dhar suggests that continuous soybean cultivation is associated with soil degradation, alongside greater rainfall variability and pest pressures~\cite{sharma2020}. These factors can increase supply variability within districts and may interact with broader market conditions, making price stability more difficult to achieve.

\subsection{Agricultural Price Volatility as a Multi-Scale System}
\label{subsec:multiscale}

The individual district-level variables show modest associations with annual crop price volatility. After accounting for district and year effects, the standardised associations range from about 0.05 to 0.15 standard deviations of the residualised volatility measure. The within-$R^2$ values are also small. This indicates that the three variables capture only a limited part of the variation in annual volatility. It does not, by itself, identify which other factors account for the remaining variation.

The comparison between wheat and soybean shows a difference in their residual cross-district dependence. For wheat, the post-estimation CD test is not statistically significant after district and year effects are included. For soybean, dependence remains statistically significant after the two-way fixed effects and CCE specifications. These tests identify different patterns of common movement, but they do not reveal its source. The monthly prediction exercise provides a separate result: MSP improves wheat predictions during the 2024 comparison period, but does not improve soybean predictions. This concerns the predictive information contained in the MSP series and should not be interpreted as evidence that MSP stabilises wheat prices or has no stabilising role for soybean.

Taken together, the findings suggest that local conditions are only one part of the wider setting in which agricultural prices are formed. Their associations with volatility differ across the two crops, and the remaining common movements, particularly for soybean, warrant further investigation. More direct information on market links, procurement, weather, and international prices would help identify which factors contribute to these patterns.

\subsection{Limitations}

Several limitations should be considered when interpreting the results.

First, some of the socio-governance variables are only imperfect measures of the
underlying conditions they are intended to capture. Per capita electricity
consumption is used as a proxy for agricultural electricity access because
consistent district level data on agricultural electricity use are not available.
However, household and agricultural electrification have followed different
patterns in India since the early 2000s, which means that this proxy may not fully capture electricity available to agriculture~\cite{raypullabhotla2023}. The agricultural labour series is also constructed rather than observed annually: values for 2002--2010 are geometrically interpolated, and values for 2012--2020 are extrapolated using the same district-specific growth rate derived from the 2001 and 2011 Census figures. Except for the census observations, the series therefore follows a mechanically imposed district-specific growth path. Its estimated association may partly reflect differences in these projected trends rather than independently observed year-to-year changes in agricultural employment. The robustness checks provide some support for the irrigation association, while the electricity and labour estimates should be interpreted more cautiously.

Second, the dependent variable is not directly observed but estimated in a
two-stage procedure. The EGARCH models are first used to obtain monthly
conditional volatility measures, which are then aggregated into annual
volatility measures for the panel analysis. In the current sample, annual volatility is calculated from between six and twelve observed months. Since the annual variance is the sum of the available monthly variances, district-years with more observed months may have larger values partly because more months are included. Controlling for the number of reporting months does not fully resolve this comparability issue. A specification restricted to district-years with all twelve months of data is needed to assess whether the main findings are sensitive to unequal annual coverage. As Pagan~\cite{pagan1984} notes,
regression models that use generated variables can underestimate standard errors
when uncertainty from the first stage estimation is not fully accounted for.
The reported significance levels should therefore be interpreted with this
limitation in mind.

Third, although the two-way fixed effects specification accounts for time-invariant district characteristics and shocks common to districts in each year, it cannot account for every unobserved factor that varies across districts and over time. District-specific rainfall, pest incidence, market arrivals, procurement intensity, and changes in storage or transport conditions may be associated with both the explanatory variables and price volatility. The absence of consistent district-level data on these factors leaves scope for omitted-variable bias. Future work could incorporate such measures where reliable data are available.

Fourth, the panel covers fifteen years, which limits the amount of time-series
information available for estimation. Although Driscoll-Kraay standard errors
and the Common Correlated Effects estimator are used to address cross-sectional
dependence, both approaches have properties that are more reliable with longer
time dimensions~\cite{driscollkraay1998,pesaran2006}. Alternative approaches, including fixed-$b$ methods~\cite{vogelsang2012} and interactive fixed effects~\cite{phillipswilliams2024}, could be explored in future work to better address the challenges associated with short panels and unobserved common factors.

Fifth, net sown area is not included as an explanatory variable. This is a
deliberate choice because production decisions and price volatility are likely to
be jointly related. Farmers respond to expected prices when making planting
decisions, while production choices can in turn affect future prices and their
volatility~\cite{nerlove1958,askaricummings1977}. Modelling this relationship explicitly would require a separate supply response framework and is beyond the scope of this study.

Finally, the analysis is restricted to Madhya Pradesh over the period 2006-2020.
This provides a useful setting for studying the relationship between
socio-governance conditions and agricultural price volatility, but the findings
should not be assumed to apply directly to other states or regions. Differences
in institutional arrangements, market structure, agricultural practices, and
policy implementation may produce different relationships elsewhere.

\section{Conclusion}
\label{sec:conclusion}

The results of this study point to a simple but important idea: the relationship
between local governance and agricultural price volatility cannot be understood
without considering the wider system in which prices are formed. District level
conditions matter, but they do not operate independently of national institutions, common economic shocks, or broader market forces. The strength and direction of these relationships also differ across crops.

The contrast between wheat and soybean is clear in the residual dependence tests. For wheat, there is no statistically significant evidence of residual cross-district dependence after district and year effects are included. For soybean, dependence remains statistically significant after the two-way fixed effects and CCE specifications. These results show that the extent of common movement differs across the two crop markets, although the analysis does not identify the source of the remaining dependence. This does not mean that local conditions are unimportant. Rather, their association with volatility needs to be understood in the context of the wider market and institutional environment. In the separate monthly prediction exercise, including MSP improves wheat predictions during the 2024 comparison period but does not improve soybean predictions. This difference concerns predictive performance and does not establish that MSP stabilises wheat prices or has no stabilising role for soybean. More generally, the findings are consistent with viewing local infrastructure, national policy, and wider market conditions as connected parts of agricultural price formation, while recognising that the present analysis does not directly identify all of those connections.

This study also shows the value of combining volatility modelling, panel analysis, and nowcasting. These methods capture different aspects of price
behaviour and, when considered together, provide a broader picture of how
agricultural prices change over time. At the same time, some questions remain
unresolved because of the cross-sectional dependence in the data, the limitations
of the governance measures, and the relatively short time period covered by the
panel. Future research could address these limitations by using longer time
series, more direct measures of agricultural infrastructure, and data on spatial
market links, environmental conditions, and international commodity prices.
This would allow a more detailed examination of how local and external shocks
move through agricultural markets and how these effects differ across regions and
over time.

The broader contribution of the study therefore is to show that price volatility is a multi-scale phenomenon, in which the relevance of local governance depends on the institutional and market structures surrounding it. Recognising this provides a more useful basis for understanding differences across crops and for thinking about agricultural price stabilisation as part of a
larger interconnected system.

\FloatBarrier


\appendix
\section{Note on Price Data}
\label{app:pricedata}
The price series were cleaned in three stages. First, observations were restricted to the 2006-2020 period and to districts represented in the
socio-governance dataset. Second, Shajapur district was excluded because wheat
prices recorded during August and September 2014 increased to between two and
five times the surrounding observations before immediately returning to previous
levels. These values are inconsistent with the official Farm Harvest Price
statistics for the corresponding years and were therefore treated as data entry
errors rather than genuine market outcomes. Third, annual volatility was
calculated only for district-years containing at least six months of reported
prices. District-years with fewer observations provide insufficient information
for constructing the annual volatility measure. After these cleaning steps, the
final sample consists of 42 wheat producing districts and 41 soybean producing
districts, yielding 602 wheat and 538 soybean district-year observations for the
panel analysis.

An additional cleaning rule was applied when constructing monthly log returns.
A return was calculated only when two consecutive price observations were
separated by exactly one calendar month. When a price observation was missing
for one or more intervening months, the next available observation was not
treated as the following month's price. Instead, the return across the gap was
set to missing. This prevents a multi-month change in price from being treated
as a one month return, which would artificially increase the estimated monthly
volatility. Missing months were not filled by interpolation for the purpose of
calculating returns. This procedure removes 105 monthly wheat observations and
262 monthly soybean observations from the return series, but does not exclude
any district from the analysis.

\section{Summary Statistics}
\label{app:summarystats}

Table~\ref{tab:summarystats} reports descriptive statistics for the three governance regressors, the two crop MSP series, and the two annual crop price volatility measures used throughout the paper. The governance and MSP variables are drawn from the full annual panel (44 districts, 2006--2020, 660 district-year rows). The two volatility measures have smaller sample sizes, since some district-years are dropped during the price-data cleaning steps described in Section~\ref{sec:datamethods}.

Table~\ref{tab:withinsd} reports the overall, between-district, and two-way
fixed effects residual standard deviations for the variables used in the panel
regressions. The overall standard deviation describes the total variation in each
variable, while the between-district standard deviation captures differences across districts. The two-way fixed effects residual standard deviation measures the variation remaining after accounting for both district and year fixed effects and therefore provides the appropriate benchmark for interpreting the substantive magnitude of the estimated coefficients in the two-way fixed effects model. The two panels differ slightly because the wheat and soybean estimation samples do not contain identical sets of district-years.

\begin{table}[htbp]
\caption{Summary Statistics\label{tab:summarystats}}
\begin{tabular}{lccccccc}
\toprule
\textbf{Variable} & \textbf{Unit} & \textbf{$N$} & \textbf{Mean} & \textbf{SD} & \textbf{Min} & \textbf{Max} \\
\colrule
Net irrigated area   & 1,000 hectares              & 660 & 194.97  & 108.66 & 1.36   & 513.40  \\
per-capita electricity consumption    & kWh per capita               & 660 & 383.99  & 223.68 & 19.00  & 1392.00 \\
Agricultural labour   & 1,000 persons                & 660 & 281.04  & 128.70 & 68.83  & 749.28  \\
Wheat MSP              & Rs per quintal               & 660 & 1322.33 & 364.62 & 650.00 & 1925.00 \\
Soybean MSP             & Rs per quintal               & 660 & 2296.93 & 907.44 & 1020.00 & 3880.00 \\
Wheat volatility        & unitless (volatility score) & 602 & 0.1716  & 0.0862 & 0.0389 & 0.7384  \\
Soybean volatility      & unitless (volatility score) & 538 & 0.2860  & 0.1233 & 0.1256 & 1.0772  \\
\botrule
\end{tabular}
\vspace{4pt}
\begin{minipage}{\linewidth}\footnotesize
\textit{Note:} Wheat volatility and soybean volatility refer to annual crop price volatility (Section~\ref{subsec:arv}). SD = standard deviation.
\end{minipage}
\end{table}

\begin{table}[htbp]
\caption{Standard Deviations and Two-Way Fixed Effects Residual Variation\label{tab:withinsd}}
\begin{tabular}{lcccc}
\toprule
\textbf{Variable} & \textbf{$N$} & \textbf{Overall SD} &
\textbf{\begin{tabular}[b]{@{}c@{}}Between-\\District SD\end{tabular}} & \textbf{\begin{tabular}[b]{@{}c@{}}Two-Way FE\\Residual SD\end{tabular}} \\
\colrule
\multicolumn{5}{l}{\textit{Panel A: Wheat estimation sample}} \\[0.2em]
Net irrigated area   & 602 & 109.45 & 96.10 & 37.67 \\
Per-capita electricity consumption & 602 & 222.53 & 153.67 & 80.40 \\
Agricultural labour  & 602 & 130.90 & 111.84 & 34.39 \\
Wheat volatility     & 602 & 0.0862 & 0.0576 & 0.0541 \\
\colrule
\multicolumn{5}{l}{\textit{Panel B: Soybean estimation sample}} \\[0.2em]
Net irrigated area   & 538 & 109.33 & 99.46 & 38.27 \\
Per-capita electricity consumption & 538 & 227.78 & 163.94 & 82.53 \\
Agricultural labour  & 538 & 131.58 & 111.49 & 34.61 \\
Soybean volatility   & 538 & 0.1233 & 0.1012 & 0.0715 \\
\botrule
\end{tabular}
\vspace{4pt}
\begin{minipage}{\linewidth}\footnotesize
\textit{Note:} Overall SD is the standard deviation of each variable in the
corresponding estimation sample. Between-District SD captures variation in
district-specific means. Two-Way FE Residual SD is the standard deviation of the
residuals obtained after regressing each variable on district and year fixed effects. All calculations use the exact district-year sample for the corresponding crop regression.
\end{minipage}
\end{table}

\FloatBarrier
\section{OLS, Random Effects, and Fixed Effects Results}
\label{app:ols}

The positive MSP coefficient in the OLS, RE, and one-way FE columns below reflects a time trend artefact: both MSP and price volatility trended upward over 2006-2020, rather than a causal effect. The two-way fixed effects specification with Driscoll-Kraay standard errors in
Table~\ref{tab:mainreg} is the preferred and consistent estimator; the columns here are reported for transparency and comparison only.

\begin{table}[htbp]
\caption{Wheat: Annual Crop Price Volatility, All Specifications\label{tab:appwheat}}
\resizebox{\textwidth}{!}{\begin{tabular}{lccccc}
\toprule
\textbf{Variable} & OLS & RE & FE (District) & 2WFE & 2WFE (DK) \\
\colrule
Net irrigated area  & $-$8.33e-05$^{**}$ & 1.13e-04$^{**}$ & 2.66e-04$^{***}$ & 2.19e-04$^{***}$ & 2.19e-04$^{***}$ \\
                     & (3.51e-05) & (5.45e-05) & (6.64e-05) & (6.42e-05) & (5.82e-05) \\
Per-capita electricity consumption & $-$5.81e-05$^{***}$ & 1.86e-05 & 6.16e-05$^{**}$ & 7.28e-05$^{**}$ & 7.28e-05$^{***}$ \\
                     & (1.96e-05) & (2.61e-05) & (2.92e-05) & (2.85e-05) & (2.35e-05) \\
Agricultural labour  & $-$4.54e-06 & $-$3.23e-05 & $-$8.55e-05 & $-$9.44e-05 & $-$9.44e-05$^{**}$ \\
                     & (2.98e-05) & (5.41e-05) & (7.26e-05) & (7.03e-05) & (3.88e-05) \\
Wheat MSP            & $-$3.94e-05$^{***}$ & $-$8.43e-05$^{***}$ & $-$1.09e-04$^{***}$ & Dropped & Dropped \\
                     & (1.24e-05) & (1.44e-05) & (1.66e-05) & (absorbed by year FE) & (absorbed by year FE) \\
\colrule
District FE & No & No & Yes & Yes & Yes \\
Year FE     & No & No & No  & Yes & Yes \\
$R^2$       & 0.121 & 0.158 & 0.192 & 0.031 & 0.031 \\
\botrule
\end{tabular}}
\vspace{4pt}
\begin{minipage}{\linewidth}\footnotesize
\textit{Note:} Dependent variable: annual crop price volatility (EGARCH, square-root
scale). $N = 602$. $^{***} p<0.01$, $^{**} p<0.05$, $^{\dagger} p<0.10$. Standard errors in
parentheses. DK = Driscoll-Kraay.
\end{minipage}
\end{table}

\begin{table}[htbp]
\caption{Soybean: Annual Crop Price Volatility, All Specifications\label{tab:appsoy}}
\resizebox{\textwidth}{!}{\begin{tabular}{lccccc}
\toprule
\textbf{Variable} & OLS & RE & FE (District) & 2WFE & 2WFE (DK) \\
\colrule
Net irrigated area  & $-$3.52e-04$^{***}$ & $-$2.53e-04$^{***}$ & $-$1.92e-04$^{\dagger}$ & $-$1.00e-04 & $-$1.00e-04 \\
                     & (5.31e-05) & (8.39e-05) & (1.04e-04) & (8.90e-05) & (7.97e-05) \\
Per-capita electricity consumption & $-$1.05e-04$^{***}$ & $-$1.48e-04$^{***}$ & $-$1.63e-04$^{***}$ & $-$1.04e-04$^{***}$ & $-$1.04e-04$^{***}$ \\
                     & (2.91e-05) & (3.94e-05) & (4.45e-05) & (3.92e-05) & (2.09e-05) \\
Agricultural labour  & 1.91e-05 & 2.41e-05 & 7.28e-05 & 2.03e-04$^{**}$ & 2.03e-04$^{***}$ \\
                     & (4.43e-05) & (8.21e-05) & (1.12e-04) & (9.81e-05) & (6.34e-05) \\
Soybean MSP          & 7.57e-06 & 8.19e-06 & 4.14e-06 & Dropped & Dropped \\
                     & (7.96e-06) & (9.47e-06) & (1.10e-05) & (absorbed by year FE) & (absorbed by year FE) \\
\colrule
District FE & No & No & Yes & Yes & Yes \\
Year FE     & No & No & No  & Yes & Yes \\
$R^2$       & 0.145 & 0.133 & 0.099 & 0.024 & 0.024 \\
\botrule
\end{tabular}}
\vspace{4pt}
\begin{minipage}{\linewidth}\footnotesize
\textit{Note:} Dependent variable: annual crop price volatility (EGARCH, square-root
scale). $N = 538$. $^{***} p<0.01$, $^{**} p<0.05$, $^{\dagger} p<0.10$. Standard errors in
parentheses. DK = Driscoll-Kraay.
\end{minipage}
\end{table}

\FloatBarrier
\section{EGARCH Model Selection and Parameter Estimates}
\label{app:egarch}

For each district, we searched over all 27 combinations of EGARCH$(p,o,q)$ with $p,o,q \in
\{1,2,3\}$ and selected the combination with the lowest AIC (Section~\ref{subsec:egarch}).
Table~\ref{tab:egarch-summary-wheat} and Table~\ref{tab:egarch-summary-soy} report the winning
$(p,o,q)$ combination and its AIC for every wheat and soybean district respectively.
Table~\ref{tab:egarch-params-wheat} and Table~\ref{tab:egarch-params-soy} report the full
parameter estimates and standard errors of each district's winning model. The complete
27-combination AIC grid for every district, which is too large to print here, is available in
the replication files (\texttt{wheat\_egarch\_full\_grid.csv} and
\texttt{soy\_egarch\_full\_grid.csv}).

{\footnotesize
\begin{longtable}{lcccc}
\caption{Wheat: Winning EGARCH$(p,o,q)$ Specification by District}\label{tab:egarch-summary-wheat} \\
\hline
\textbf{District} & $p$ & $o$ & $q$ & \textbf{AIC} \\
\hline
\endfirsthead
\multicolumn{5}{c}{\textit{Table~\ref{tab:egarch-summary-wheat} continued}} \\
\hline
\textbf{District} & $p$ & $o$ & $q$ & \textbf{AIC} \\
\hline
\endhead
Barwani & 3 & 1 & 3 & 934.16 \\
Betul & 1 & 1 & 2 & 990.97 \\
Bhind & 2 & 1 & 2 & 991.26 \\
Bhopal & 2 & 3 & 3 & 1049.12 \\
Chhatarpur & 3 & 2 & 3 & 602.62 \\
Chhindwara & 1 & 2 & 1 & 975.63 \\
Damoh & 2 & 1 & 1 & 933.67 \\
Datia & 1 & 2 & 1 & 976.75 \\
Dewas & 3 & 2 & 3 & 1025.29 \\
Dhar & 2 & 2 & 1 & 975.14 \\
Dindori & 2 & 2 & 3 & 571.91 \\
Guna & 3 & 1 & 3 & 986.20 \\
Gwalior & 2 & 1 & 3 & 992.29 \\
Harda & 3 & 2 & 1 & 1019.29 \\
Indore & 2 & 2 & 1 & 1009.17 \\
Jabalpur & 1 & 1 & 3 & 1021.12 \\
Jhabua & 1 & 1 & 2 & 917.92 \\
Katni & 3 & 1 & 1 & 774.92 \\
Khandwa & 2 & 2 & 2 & 1040.38 \\
Khargone & 2 & 3 & 2 & 997.12 \\
Mandla & 2 & 1 & 3 & 864.49 \\
Mandsaur & 2 & 2 & 2 & 997.51 \\
Morena & 2 & 3 & 3 & 1009.79 \\
Narmadapuram & 2 & 2 & 1 & 1044.76 \\
Narsinghpur & 1 & 2 & 1 & 1067.11 \\
Neemuch & 2 & 1 & 1 & 1022.82 \\
Panna & 2 & 2 & 2 & 807.43 \\
Raisen & 3 & 1 & 3 & 989.25 \\
Rajgarh & 2 & 3 & 2 & 1013.22 \\
Ratlam & 3 & 3 & 3 & 1070.18 \\
Rewa & 1 & 3 & 1 & 923.95 \\
Sagar & 1 & 2 & 1 & 1040.51 \\
Satna & 1 & 1 & 3 & 925.75 \\
Sehore & 2 & 3 & 3 & 1084.06 \\
Seoni & 3 & 3 & 3 & 922.49 \\
Shahdol & 2 & 3 & 2 & 560.79 \\
Shivpuri & 1 & 2 & 1 & 1020.85 \\
Sidhi & 2 & 3 & 3 & 707.55 \\
Tikamgarh & 2 & 1 & 1 & 876.56 \\
Ujjain & 3 & 2 & 3 & 1096.79 \\
Umaria & 2 & 3 & 2 & 588.80 \\
Vidisha & 2 & 1 & 1 & 1001.04 \\
\hline
\end{longtable}
}

{\footnotesize
\begin{longtable}{lcccc}
\caption{Soybean: Winning EGARCH$(p,o,q)$ Specification by District}\label{tab:egarch-summary-soy} \\
\hline
\textbf{District} & $p$ & $o$ & $q$ & \textbf{AIC} \\
\hline
\endfirsthead
\multicolumn{5}{c}{\textit{Table~\ref{tab:egarch-summary-soy} continued}} \\
\hline
\textbf{District} & $p$ & $o$ & $q$ & \textbf{AIC} \\
\hline
\endhead
Barwani & 2 & 1 & 1 & 1096.70 \\
Betul & 2 & 1 & 1 & 1161.55 \\
Bhopal & 2 & 1 & 1 & 1133.86 \\
Chhatarpur & 1 & 3 & 1 & 680.87 \\
Chhindwara & 2 & 3 & 1 & 1187.09 \\
Damoh & 1 & 3 & 1 & 1143.09 \\
Datia & 1 & 1 & 1 & 719.93 \\
Dewas & 3 & 3 & 1 & 1159.13 \\
Dhar & 2 & 1 & 1 & 1124.17 \\
Dindori & 1 & 3 & 1 & 734.14 \\
Guna & 1 & 1 & 1 & 1142.96 \\
Gwalior & 2 & 1 & 3 & 874.27 \\
Harda & 2 & 3 & 1 & 1184.97 \\
Indore & 3 & 2 & 1 & 1145.79 \\
Jabalpur & 2 & 1 & 1 & 1151.82 \\
Jhabua & 2 & 2 & 2 & 1053.39 \\
Katni & 1 & 1 & 1 & 749.20 \\
Khandwa & 2 & 1 & 2 & 1162.97 \\
Khargone & 1 & 2 & 1 & 1168.25 \\
Mandla & 1 & 1 & 2 & 639.92 \\
Mandsaur & 3 & 2 & 1 & 1166.75 \\
Morena & 1 & 1 & 1 & 813.18 \\
Narmadapuram & 1 & 1 & 1 & 1175.33 \\
Narsinghpur & 3 & 1 & 3 & 1164.82 \\
Neemuch & 2 & 3 & 2 & 1105.99 \\
Panna & 3 & 3 & 3 & 724.57 \\
Raisen & 3 & 2 & 1 & 1123.69 \\
Rajgarh & 2 & 2 & 1 & 1158.19 \\
Ratlam & 2 & 3 & 1 & 1159.39 \\
Rewa & 2 & 3 & 3 & 1123.34 \\
Sagar & 1 & 1 & 2 & 1150.83 \\
Satna & 2 & 1 & 1 & 1129.93 \\
Sehore & 2 & 2 & 1 & 1164.29 \\
Seoni & 3 & 1 & 3 & 1033.91 \\
Shahdol & 1 & 1 & 1 & 679.29 \\
Shivpuri & 1 & 1 & 2 & 1188.19 \\
Sidhi & 3 & 1 & 3 & 332.75 \\
Tikamgarh & 1 & 3 & 1 & 1010.79 \\
Ujjain & 2 & 1 & 1 & 1168.28 \\
Umaria & 2 & 3 & 3 & 502.53 \\
Vidisha & 2 & 1 & 1 & 1172.43 \\
\hline
\end{longtable}
}

{\footnotesize
\begin{longtable}{llcc}
\caption{Wheat: Winning Model Parameter Estimates by District}\label{tab:egarch-params-wheat} \\
\hline
\textbf{District} & \textbf{Parameter} & \textbf{Estimate} & \textbf{Std.\ Error} \\
\hline
\endfirsthead
\multicolumn{4}{c}{\textit{Table~\ref{tab:egarch-params-wheat} continued}} \\
\hline
\textbf{District} & \textbf{Parameter} & \textbf{Estimate} & \textbf{Std.\ Error} \\
\hline
\endhead
Barwani & $\mu$ & 0.4062 & 0.0076 \\
 & $\omega$ & 0.0892 & 0.0001 \\
 & $\alpha_1$ & 0.7836 & 0.0075 \\
 & $\alpha_2$ & -0.3996 & 0.0049 \\
 & $\alpha_3$ & -0.9531 & 0.0142 \\
 & $\gamma_1$ & 0.4498 & 0.0084 \\
 & $\beta_1$ & 0.1422 & 0.0000 \\
 & $\beta_2$ & 0.2085 & 0.0000 \\
 & $\beta_3$ & 0.5843 & 0.0000 \\
 & $\nu$ & 4.9870 & 1.6892 \\
Betul & $\mu$ & 0.8132 & 0.2907 \\
 & $\omega$ & 1.3768 & 0.5324 \\
 & $\alpha_1$ & 0.7679 & 0.1782 \\
 & $\gamma_1$ & -0.3085 & 0.1415 \\
 & $\beta_1$ & 0.1715 & 0.1528 \\
 & $\beta_2$ & 0.3547 & 0.1462 \\
 & $\nu$ & 8.8490 & 6.2066 \\
Bhind & $\mu$ & 0.8536 & 0.0215 \\
 & $\omega$ & 0.1732 & 0.0000 \\
 & $\alpha_1$ & 0.2284 & 0.0046 \\
 & $\alpha_2$ & -0.7983 & 0.0041 \\
 & $\gamma_1$ & 0.3470 & 0.0046 \\
 & $\beta_1$ & 0.0902 & 0.0000 \\
 & $\beta_2$ & 0.8291 & 0.0000 \\
 & $\nu$ & 4.9234 & 1.6323 \\
Bhopal & $\mu$ & 0.5135 & 0.0008 \\
 & $\omega$ & 0.3835 & 0.0002 \\
 & $\alpha_1$ & -0.0786 & 0.0255 \\
 & $\alpha_2$ & -0.5749 & 0.0322 \\
 & $\gamma_1$ & -0.1540 & 0.0089 \\
 & $\gamma_2$ & -0.1964 & 0.0174 \\
 & $\gamma_3$ & 0.0392 & 0.0142 \\
 & $\beta_1$ & 0.1960 & 0.0000 \\
 & $\beta_2$ & 0.0008 & 0.0002 \\
 & $\beta_3$ & 0.6657 & 0.0000 \\
 & $\nu$ & 7.4011 & 3.2240 \\
Chhatarpur & $\mu$ & 0.8045 & 0.0418 \\
 & $\omega$ & 0.1319 & 0.0017 \\
 & $\alpha_1$ & 0.1486 & 0.0110 \\
 & $\alpha_2$ & 0.3127 & 0.0118 \\
 & $\alpha_3$ & -1.1532 & 0.0066 \\
 & $\gamma_1$ & -0.0086 & 0.0064 \\
 & $\gamma_2$ & 0.2627 & 0.0144 \\
 & $\beta_1$ & 0.1634 & 0.0000 \\
 & $\beta_2$ & 0.0624 & 0.0000 \\
 & $\beta_3$ & 0.7281 & 0.0000 \\
 & $\nu$ & 17.3649 & 3.3455 \\
Chhindwara & $\mu$ & 0.5164 & 0.2464 \\
 & $\omega$ & 0.3081 & 0.2005 \\
 & $\alpha_1$ & 0.1434 & 0.0996 \\
 & $\gamma_1$ & -0.0877 & 0.1351 \\
 & $\gamma_2$ & 0.2237 & 0.1406 \\
 & $\beta_1$ & 0.8866 & 0.0746 \\
 & $\nu$ & 4.4766 & 1.5757 \\
Damoh & $\mu$ & 0.6334 & 0.0717 \\
 & $\omega$ & 0.0872 & 0.0001 \\
 & $\alpha_1$ & 0.6333 & 0.1922 \\
 & $\alpha_2$ & -0.8765 & 0.1956 \\
 & $\gamma_1$ & 0.1770 & 0.0228 \\
 & $\beta_1$ & 0.9640 & 0.0000 \\
 & $\nu$ & 8.0322 & 4.9172 \\
Datia & $\mu$ & 0.4111 & 0.1118 \\
 & $\omega$ & 0.0355 & 0.0000 \\
 & $\alpha_1$ & -0.1963 & 0.0001 \\
 & $\gamma_1$ & 0.0611 & 0.0187 \\
 & $\gamma_2$ & -0.0394 & 0.0083 \\
 & $\beta_1$ & 0.9829 & 0.0000 \\
 & $\nu$ & 4.3332 & 0.9300 \\
Dewas & $\mu$ & 0.4784 & 0.3470 \\
 & $\omega$ & 0.2216 & 0.0029 \\
 & $\alpha_1$ & 0.7386 & 0.1111 \\
 & $\alpha_2$ & -0.6727 & 0.0758 \\
 & $\alpha_3$ & -0.5816 & 0.1288 \\
 & $\gamma_1$ & -0.0526 & 0.1790 \\
 & $\gamma_2$ & 0.4698 & 0.0319 \\
 & $\beta_1$ & 0.0000 & 0.0002 \\
 & $\beta_2$ & 0.7011 & 0.0000 \\
 & $\beta_3$ & 0.2075 & 0.0000 \\
 & $\nu$ & 35.9374 & 77.9159 \\
Dhar & $\mu$ & 0.7983 & 0.0046 \\
 & $\omega$ & 0.0449 & 0.0000 \\
 & $\alpha_1$ & 0.4221 & 0.0069 \\
 & $\alpha_2$ & -0.6442 & 0.0036 \\
 & $\gamma_1$ & -0.3621 & 0.0064 \\
 & $\gamma_2$ & 0.5612 & 0.0054 \\
 & $\beta_1$ & 0.9794 & 0.0000 \\
 & $\nu$ & 6.4565 & 0.9549 \\
Dindori & $\mu$ & 0.3455 & 0.0129 \\
 & $\omega$ & 1.4300 & 0.0382 \\
 & $\alpha_1$ & 2.4370 & 0.0247 \\
 & $\alpha_2$ & 1.2779 & 0.0171 \\
 & $\gamma_1$ & 0.6462 & 0.0211 \\
 & $\gamma_2$ & 0.6891 & 0.1888 \\
 & $\beta_1$ & 0.0026 & 0.0444 \\
 & $\beta_2$ & 0.0689 & 0.0402 \\
 & $\beta_3$ & 0.8066 & 0.0004 \\
 & $\nu$ & 2.5383 & 0.1314 \\
Guna & $\mu$ & 0.3709 & 0.0070 \\
 & $\omega$ & 0.2289 & 0.0000 \\
 & $\alpha_1$ & 0.4115 & 0.0002 \\
 & $\alpha_2$ & 0.0692 & 0.0004 \\
 & $\alpha_3$ & -0.9953 & 0.0005 \\
 & $\gamma_1$ & -0.1333 & 0.0026 \\
 & $\beta_1$ & 0.1629 & 0.0000 \\
 & $\beta_2$ & 0.0561 & 0.0000 \\
 & $\beta_3$ & 0.6957 & 0.0000 \\
 & $\nu$ & 17.8575 & 1.1458 \\
Gwalior & $\mu$ & 0.5576 & 0.0001 \\
 & $\omega$ & 0.1886 & 0.0000 \\
 & $\alpha_1$ & 0.1294 & 0.0497 \\
 & $\alpha_2$ & -0.5497 & 0.0040 \\
 & $\gamma_1$ & 0.2165 & 0.1347 \\
 & $\beta_1$ & 0.5187 & 0.0000 \\
 & $\beta_2$ & 0.0223 & 0.0000 \\
 & $\beta_3$ & 0.3843 & 0.0000 \\
 & $\nu$ & 5.6869 & 11.8424 \\
Harda & $\mu$ & 0.7840 & 1.3632 \\
 & $\omega$ & 0.0753 & 0.0012 \\
 & $\alpha_1$ & 0.4108 & 0.1116 \\
 & $\alpha_2$ & -0.5159 & 0.4027 \\
 & $\alpha_3$ & -0.1190 & 0.3606 \\
 & $\gamma_1$ & -0.3252 & 0.3475 \\
 & $\gamma_2$ & 0.3773 & 0.4753 \\
 & $\beta_1$ & 0.9704 & 0.0000 \\
 & $\nu$ & 5.3459 & 1.9341 \\
Indore & $\mu$ & 0.6955 & 0.0196 \\
 & $\omega$ & 0.0694 & 0.0001 \\
 & $\alpha_1$ & 0.2470 & 0.0219 \\
 & $\alpha_2$ & -0.4546 & 0.0217 \\
 & $\gamma_1$ & -0.3767 & 0.0185 \\
 & $\gamma_2$ & 0.3988 & 0.0191 \\
 & $\beta_1$ & 0.9718 & 0.0000 \\
 & $\nu$ & 6.8448 & 0.2186 \\
Jabalpur & $\mu$ & 0.4291 & 0.0040 \\
 & $\omega$ & 0.2314 & 0.1715 \\
 & $\alpha_1$ & 0.2127 & 0.1346 \\
 & $\gamma_1$ & -0.0512 & 0.1475 \\
 & $\beta_1$ & 0.0000 & 0.0384 \\
 & $\beta_2$ & 0.0000 & 0.1172 \\
 & $\beta_3$ & 0.9209 & 0.1224 \\
 & $\nu$ & 5.4114 & 1.7100 \\
Jhabua & $\mu$ & 0.4469 & 0.1890 \\
 & $\omega$ & 0.4793 & 0.3443 \\
 & $\alpha_1$ & 0.7637 & 0.3188 \\
 & $\gamma_1$ & 0.1961 & 0.1179 \\
 & $\beta_1$ & 0.3329 & 0.1060 \\
 & $\beta_2$ & 0.5430 & 0.1148 \\
 & $\nu$ & 2.8738 & 0.7146 \\
Katni & $\mu$ & 0.1618 & 0.0307 \\
 & $\omega$ & 0.0981 & 0.0000 \\
 & $\alpha_1$ & -0.0153 & 0.0040 \\
 & $\alpha_2$ & -0.5675 & 0.0026 \\
 & $\alpha_3$ & 0.3588 & 0.0097 \\
 & $\gamma_1$ & -0.0252 & 0.0007 \\
 & $\beta_1$ & 0.9645 & 0.0000 \\
 & $\nu$ & 9.8885 & 4.8144 \\
Khandwa & $\mu$ & 0.9349 & 0.0000 \\
 & $\omega$ & 0.3548 & 0.0000 \\
 & $\alpha_1$ & 0.7790 & 0.0000 \\
 & $\alpha_2$ & -0.9175 & 0.0000 \\
 & $\gamma_1$ & -0.1375 & 0.0000 \\
 & $\gamma_2$ & 0.1121 & 0.0000 \\
 & $\beta_1$ & 0.1987 & 0.0000 \\
 & $\beta_2$ & 0.6761 & 0.0000 \\
 & $\nu$ & 9.1875 & 3.4695 \\
Khargone & $\mu$ & 0.3887 & 0.1370 \\
 & $\omega$ & 0.0499 & 0.0001 \\
 & $\alpha_1$ & 0.7733 & 0.0643 \\
 & $\alpha_2$ & -1.0982 & 0.0678 \\
 & $\gamma_1$ & -0.4350 & 0.0002 \\
 & $\gamma_2$ & 0.2358 & 0.0029 \\
 & $\gamma_3$ & 0.2896 & 0.0016 \\
 & $\beta_1$ & 0.4962 & 0.0000 \\
 & $\beta_2$ & 0.4732 & 0.0000 \\
 & $\nu$ & 7.6401 & 0.8556 \\
Mandla & $\mu$ & 0.2621 & 0.1170 \\
 & $\omega$ & 4.0022 & 33.3882 \\
 & $\alpha_1$ & 2.2876 & 17.9089 \\
 & $\alpha_2$ & 2.5622 & 20.6427 \\
 & $\gamma_1$ & -0.7246 & 6.7456 \\
 & $\beta_1$ & 0.0000 & 0.3843 \\
 & $\beta_2$ & 0.3307 & 0.6779 \\
 & $\beta_3$ & 0.4264 & 0.2834 \\
 & $\nu$ & 2.0500 & 0.8681 \\
Mandsaur & $\mu$ & 1.0425 & 0.0002 \\
 & $\omega$ & 0.2750 & 0.0000 \\
 & $\alpha_1$ & 0.6653 & 0.0108 \\
 & $\alpha_2$ & -1.1269 & 0.0124 \\
 & $\gamma_1$ & 0.1800 & 0.0120 \\
 & $\gamma_2$ & 0.3396 & 0.0247 \\
 & $\beta_1$ & 0.3948 & 0.0000 \\
 & $\beta_2$ & 0.5089 & 0.0000 \\
 & $\nu$ & 11.3514 & 4.3085 \\
Morena & $\mu$ & 0.6506 & 0.1655 \\
 & $\omega$ & 0.7443 & 0.0074 \\
 & $\alpha_1$ & 1.1577 & 0.0182 \\
 & $\alpha_2$ & 1.0983 & 0.0008 \\
 & $\gamma_1$ & -0.0088 & 0.0300 \\
 & $\gamma_2$ & 0.2377 & 0.0113 \\
 & $\gamma_3$ & 0.2353 & 0.0018 \\
 & $\beta_1$ & 0.0097 & 0.0028 \\
 & $\beta_2$ & 0.0374 & 0.0008 \\
 & $\beta_3$ & 0.8616 & 0.0000 \\
 & $\nu$ & 3.3116 & 0.5205 \\
Narmadapuram & $\mu$ & 0.0001 & 0.0003 \\
 & $\omega$ & 0.2370 & 0.0759 \\
 & $\alpha_1$ & -0.6798 & 0.1975 \\
 & $\alpha_2$ & 0.6588 & 0.2586 \\
 & $\gamma_1$ & -0.7079 & 0.1417 \\
 & $\gamma_2$ & 0.7175 & 0.1399 \\
 & $\beta_1$ & 0.9164 & 0.0246 \\
 & $\nu$ & 3.4705 & 0.6909 \\
Narsinghpur & $\mu$ & 0.4350 & 0.3166 \\
 & $\omega$ & 0.5130 & 0.2474 \\
 & $\alpha_1$ & 0.1439 & 0.1169 \\
 & $\gamma_1$ & -0.2397 & 0.2001 \\
 & $\gamma_2$ & 0.3836 & 0.2109 \\
 & $\beta_1$ & 0.8406 & 0.0692 \\
 & $\nu$ & 4.1074 & 1.1059 \\
Neemuch & $\mu$ & 0.5162 & 0.4696 \\
 & $\omega$ & 0.0329 & 0.0002 \\
 & $\alpha_1$ & 0.4393 & 0.1708 \\
 & $\alpha_2$ & -0.6494 & 0.2368 \\
 & $\gamma_1$ & 0.0347 & 0.0096 \\
 & $\beta_1$ & 0.9837 & 0.0000 \\
 & $\nu$ & 3.7147 & 5.2754 \\
Panna & $\mu$ & 0.6119 & 0.0480 \\
 & $\omega$ & 0.0627 & 0.0000 \\
 & $\alpha_1$ & 0.2865 & 0.0574 \\
 & $\alpha_2$ & -0.5461 & 0.0608 \\
 & $\gamma_1$ & 0.1065 & 0.0270 \\
 & $\gamma_2$ & 0.0284 & 0.0272 \\
 & $\beta_1$ & 0.9309 & 0.0000 \\
 & $\beta_2$ & 0.0434 & 0.0000 \\
 & $\nu$ & 9.7217 & 0.9297 \\
Raisen & $\mu$ & 1.0891 & 0.0543 \\
 & $\omega$ & 0.2011 & 0.0797 \\
 & $\alpha_1$ & 0.6044 & 0.0016 \\
 & $\alpha_2$ & 0.2072 & 0.0158 \\
 & $\alpha_3$ & -0.3087 & 0.0622 \\
 & $\gamma_1$ & -0.0505 & 0.0023 \\
 & $\beta_1$ & 0.0297 & 0.0055 \\
 & $\beta_2$ & 0.0000 & 0.0022 \\
 & $\beta_3$ & 0.8873 & 0.0120 \\
 & $\nu$ & 53.7482 & 200.7842 \\
Rajgarh & $\mu$ & 0.6602 & 0.0162 \\
 & $\omega$ & 0.0608 & 0.0001 \\
 & $\alpha_1$ & 0.2735 & 0.0141 \\
 & $\alpha_2$ & -0.5317 & 0.0186 \\
 & $\gamma_1$ & -0.4838 & 0.0373 \\
 & $\gamma_2$ & 0.1765 & 0.0078 \\
 & $\gamma_3$ & 0.4015 & 0.0382 \\
 & $\beta_1$ & 0.2985 & 0.0000 \\
 & $\beta_2$ & 0.6775 & 0.0000 \\
 & $\nu$ & 59.2993 & 51.3190 \\
Ratlam & $\mu$ & -0.1238 & 0.0122 \\
 & $\omega$ & 0.0774 & 0.0000 \\
 & $\alpha_1$ & 0.6631 & 0.0015 \\
 & $\alpha_2$ & -0.1430 & 0.0033 \\
 & $\alpha_3$ & -0.9261 & 0.0016 \\
 & $\gamma_1$ & -0.2138 & 0.0004 \\
 & $\gamma_2$ & -0.0067 & 0.0028 \\
 & $\gamma_3$ & 0.1582 & 0.0033 \\
 & $\beta_1$ & 0.0004 & 0.0000 \\
 & $\beta_2$ & 0.2449 & 0.0000 \\
 & $\beta_3$ & 0.7318 & 0.0000 \\
 & $\nu$ & 23.7150 & 5.9021 \\
Rewa & $\mu$ & 0.8032 & 0.0104 \\
 & $\omega$ & 0.0897 & 0.0000 \\
 & $\alpha_1$ & -0.2027 & 0.0039 \\
 & $\gamma_1$ & -0.4204 & 0.0091 \\
 & $\gamma_2$ & 0.4066 & 0.0154 \\
 & $\gamma_3$ & 0.2395 & 0.0119 \\
 & $\beta_1$ & 0.9653 & 0.0000 \\
 & $\nu$ & 43.0914 & 5.9374 \\
Sagar & $\mu$ & 0.6699 & 0.0101 \\
 & $\omega$ & 0.0414 & 0.0000 \\
 & $\alpha_1$ & -0.1600 & 0.0056 \\
 & $\gamma_1$ & 0.1236 & 0.0121 \\
 & $\gamma_2$ & 0.0660 & 0.0069 \\
 & $\beta_1$ & 0.9837 & 0.0000 \\
 & $\nu$ & 11.9113 & 4.0884 \\
Satna & $\mu$ & 0.4110 & 0.0008 \\
 & $\omega$ & 0.0162 & 0.0000 \\
 & $\alpha_1$ & -0.2900 & 0.0008 \\
 & $\gamma_1$ & 0.0153 & 0.0007 \\
 & $\beta_1$ & 0.0134 & 0.0000 \\
 & $\beta_2$ & 0.9321 & 0.0000 \\
 & $\beta_3$ & 0.0474 & 0.0000 \\
 & $\nu$ & 11.0391 & 0.0208 \\
Sehore & $\mu$ & 0.4972 & 0.3412 \\
 & $\omega$ & 0.9125 & 0.3776 \\
 & $\alpha_1$ & 0.4082 & 0.1599 \\
 & $\alpha_2$ & 0.2950 & 0.1883 \\
 & $\gamma_1$ & -0.0770 & 0.1289 \\
 & $\gamma_2$ & 0.3644 & 0.1213 \\
 & $\gamma_3$ & 0.1740 & 0.1699 \\
 & $\beta_1$ & 0.0000 & 0.1794 \\
 & $\beta_2$ & 0.1103 & 0.0888 \\
 & $\beta_3$ & 0.6056 & 0.0963 \\
 & $\nu$ & 28.2703 & 62.6497 \\
Seoni & $\mu$ & 0.3723 & 0.0069 \\
 & $\omega$ & -0.0423 & 0.0001 \\
 & $\alpha_1$ & 0.0842 & 0.0249 \\
 & $\alpha_2$ & -0.2903 & 0.0026 \\
 & $\alpha_3$ & -0.3097 & 0.0079 \\
 & $\gamma_1$ & 0.1991 & 0.0299 \\
 & $\gamma_2$ & 0.1718 & 0.0037 \\
 & $\gamma_3$ & 0.0598 & 0.0149 \\
 & $\beta_1$ & 0.0006 & 0.0000 \\
 & $\beta_2$ & 0.0453 & 0.0000 \\
 & $\beta_3$ & 0.9503 & 0.0000 \\
 & $\nu$ & 6.6733 & 1.5142 \\
Shahdol & $\mu$ & 0.4954 & 0.0018 \\
 & $\omega$ & 0.0271 & 0.0000 \\
 & $\alpha_1$ & -0.8504 & 0.0008 \\
 & $\alpha_2$ & 0.2446 & 0.0008 \\
 & $\gamma_1$ & -0.5864 & 0.0004 \\
 & $\gamma_2$ & 0.3871 & 0.0003 \\
 & $\gamma_3$ & 0.8294 & 0.0004 \\
 & $\beta_1$ & 0.2526 & 0.0000 \\
 & $\beta_2$ & 0.6645 & 0.0000 \\
 & $\nu$ & 3.3462 & 0.7844 \\
Shivpuri & $\mu$ & 0.5753 & 0.2854 \\
 & $\omega$ & 0.9053 & 0.5076 \\
 & $\alpha_1$ & 0.2852 & 0.2227 \\
 & $\gamma_1$ & -0.3627 & 0.1866 \\
 & $\gamma_2$ & 0.5841 & 0.2602 \\
 & $\beta_1$ & 0.7817 & 0.1235 \\
 & $\nu$ & 2.5502 & 0.4611 \\
Sidhi & $\mu$ & 0.1997 & 0.2104 \\
 & $\omega$ & 3.3021 & 4.0846 \\
 & $\alpha_1$ & 3.3492 & 2.3560 \\
 & $\alpha_2$ & 1.1604 & 1.9152 \\
 & $\gamma_1$ & -0.9232 & 0.6639 \\
 & $\gamma_2$ & -0.1484 & 0.6736 \\
 & $\gamma_3$ & 1.8437 & 0.8613 \\
 & $\beta_1$ & 0.3984 & 0.7819 \\
 & $\beta_2$ & 0.0000 & 1.3109 \\
 & $\beta_3$ & 0.3824 & 0.6538 \\
 & $\nu$ & 2.0500 & 0.1030 \\
Tikamgarh & $\mu$ & 0.8376 & 0.3391 \\
 & $\omega$ & 0.0140 & 0.0025 \\
 & $\alpha_1$ & 0.4051 & 0.2834 \\
 & $\alpha_2$ & -0.5774 & 0.2838 \\
 & $\gamma_1$ & 0.0886 & 0.0113 \\
 & $\beta_1$ & 0.9925 & 0.0000 \\
 & $\nu$ & 5.8362 & 5.1569 \\
Ujjain & $\mu$ & 0.1337 & 0.0086 \\
 & $\omega$ & 0.2448 & 0.0000 \\
 & $\alpha_1$ & 0.5368 & 0.0164 \\
 & $\alpha_2$ & -0.2463 & 0.0178 \\
 & $\alpha_3$ & -0.8470 & 0.0157 \\
 & $\gamma_1$ & -0.2624 & 0.0004 \\
 & $\gamma_2$ & -0.0181 & 0.0011 \\
 & $\beta_1$ & 0.0011 & 0.0000 \\
 & $\beta_2$ & 0.1748 & 0.0000 \\
 & $\beta_3$ & 0.7475 & 0.0000 \\
 & $\nu$ & 10.5215 & 1.0575 \\
Umaria & $\mu$ & 0.1374 & 0.0098 \\
 & $\omega$ & 0.7868 & 0.0307 \\
 & $\alpha_1$ & 1.5480 & 0.0001 \\
 & $\alpha_2$ & 0.3073 & 0.0280 \\
 & $\gamma_1$ & -0.2890 & 0.0483 \\
 & $\gamma_2$ & -0.2500 & 0.0481 \\
 & $\gamma_3$ & -0.1803 & 0.0060 \\
 & $\beta_1$ & 0.0261 & 0.0003 \\
 & $\beta_2$ & 0.8601 & 0.0000 \\
 & $\nu$ & 2.4337 & 0.1197 \\
Vidisha & $\mu$ & 0.3288 & 0.0082 \\
 & $\omega$ & 0.1642 & 0.0000 \\
 & $\alpha_1$ & -0.0875 & 0.0004 \\
 & $\alpha_2$ & -0.1961 & 0.0016 \\
 & $\gamma_1$ & 0.0538 & 0.0022 \\
 & $\beta_1$ & 0.9385 & 0.0000 \\
 & $\nu$ & 11.5081 & 0.3814 \\
\hline
\end{longtable}
}

{\footnotesize
\begin{longtable}{llcc}
\caption{Soybean: Winning Model Parameter Estimates by District}\label{tab:egarch-params-soy} \\
\hline
\textbf{District} & \textbf{Parameter} & \textbf{Estimate} & \textbf{Std.\ Error} \\
\hline
\endfirsthead
\multicolumn{4}{c}{\textit{Table~\ref{tab:egarch-params-soy} continued.}} \\
\hline
\textbf{District} & \textbf{Parameter} & \textbf{Estimate} & \textbf{Std.\ Error} \\
\hline
\endhead
Barwani & $\mu$ & 0.2212 & 1.0003 \\
 & $\omega$ & 0.2451 & 0.0003 \\
 & $\alpha_1$ & 0.1997 & 0.0767 \\
 & $\alpha_2$ & -0.6189 & 0.0032 \\
 & $\gamma_1$ & 0.1675 & 0.0407 \\
 & $\beta_1$ & 0.9211 & 0.0000 \\
 & $\nu$ & 3.4792 & 0.7862 \\
Betul & $\mu$ & 0.5584 & 0.6185 \\
 & $\omega$ & 0.0983 & 0.0019 \\
 & $\alpha_1$ & 0.2765 & 0.0090 \\
 & $\alpha_2$ & -0.4764 & 0.0139 \\
 & $\gamma_1$ & 0.0495 & 0.0204 \\
 & $\beta_1$ & 0.9707 & 0.0000 \\
 & $\nu$ & 5.0705 & 2.3576 \\
Bhopal & $\mu$ & 0.4849 & 0.1508 \\
 & $\omega$ & 0.1580 & 0.0003 \\
 & $\alpha_1$ & 0.1702 & 0.0082 \\
 & $\alpha_2$ & -0.5081 & 0.0023 \\
 & $\gamma_1$ & 0.1573 & 0.0185 \\
 & $\beta_1$ & 0.9448 & 0.0000 \\
 & $\nu$ & 3.5216 & 0.6502 \\
Chhatarpur & $\mu$ & 0.4379 & 0.4835 \\
 & $\omega$ & 3.4422 & 0.7434 \\
 & $\alpha_1$ & 0.3672 & 0.2207 \\
 & $\gamma_1$ & 0.3381 & 0.1657 \\
 & $\gamma_2$ & -0.1702 & 0.0942 \\
 & $\gamma_3$ & -0.4283 & 0.1601 \\
 & $\beta_1$ & 0.0133 & 0.2116 \\
 & $\nu$ & 4.1650 & 2.3091 \\
Chhindwara & $\mu$ & 0.0966 & 0.4789 \\
 & $\omega$ & 0.1158 & 0.0038 \\
 & $\alpha_1$ & 0.3273 & 0.0165 \\
 & $\alpha_2$ & -0.5709 & 0.0177 \\
 & $\gamma_1$ & -0.1166 & 0.6932 \\
 & $\gamma_2$ & -0.0714 & 0.5196 \\
 & $\gamma_3$ & 0.2823 & 0.2199 \\
 & $\beta_1$ & 0.9627 & 0.0000 \\
 & $\nu$ & 4.4490 & 1.7740 \\
Damoh & $\mu$ & 0.5477 & 0.6087 \\
 & $\omega$ & 0.0180 & 0.0004 \\
 & $\alpha_1$ & -0.1723 & 0.0058 \\
 & $\gamma_1$ & -0.0116 & 0.2778 \\
 & $\gamma_2$ & 0.0046 & 0.2697 \\
 & $\gamma_3$ & 0.1175 & 0.1976 \\
 & $\beta_1$ & 0.9878 & 0.0000 \\
 & $\nu$ & 3.4094 & 0.8831 \\
Datia & $\mu$ & 0.3339 & 0.0388 \\
 & $\omega$ & 0.2934 & 0.0002 \\
 & $\alpha_1$ & -0.5565 & 0.0032 \\
 & $\gamma_1$ & -0.2114 & 0.0110 \\
 & $\beta_1$ & 0.9068 & 0.0000 \\
 & $\nu$ & 2.8164 & 0.0628 \\
Dewas & $\mu$ & 0.3363 & 0.0421 \\
 & $\omega$ & 0.1775 & 0.0001 \\
 & $\alpha_1$ & 0.3813 & 0.1879 \\
 & $\alpha_2$ & -0.5272 & 0.0867 \\
 & $\alpha_3$ & -0.1917 & 0.1105 \\
 & $\gamma_1$ & -0.3180 & 0.0652 \\
 & $\gamma_2$ & 0.2233 & 0.0680 \\
 & $\gamma_3$ & 0.2606 & 0.0359 \\
 & $\beta_1$ & 0.9399 & 0.0000 \\
 & $\nu$ & 5.8807 & 5.3552 \\
Dhar & $\mu$ & 0.6329 & 0.4245 \\
 & $\omega$ & 0.0896 & 0.0041 \\
 & $\alpha_1$ & 0.2913 & 0.0165 \\
 & $\alpha_2$ & -0.5010 & 0.0197 \\
 & $\gamma_1$ & 0.0356 & 0.0292 \\
 & $\beta_1$ & 0.9714 & 0.0000 \\
 & $\nu$ & 7.6627 & 9.0587 \\
Dindori & $\mu$ & 0.5403 & 0.3234 \\
 & $\omega$ & 0.1384 & 0.0015 \\
 & $\alpha_1$ & -0.3700 & 0.0078 \\
 & $\gamma_1$ & -0.3154 & 0.1110 \\
 & $\gamma_2$ & -0.0255 & 0.0372 \\
 & $\gamma_3$ & 0.4757 & 0.0989 \\
 & $\beta_1$ & 0.9465 & 0.0000 \\
 & $\nu$ & 3.1683 & 0.7002 \\
Guna & $\mu$ & 0.2025 & 0.1200 \\
 & $\omega$ & 0.1605 & 0.0000 \\
 & $\alpha_1$ & -0.2631 & 0.0016 \\
 & $\gamma_1$ & 0.0347 & 0.0025 \\
 & $\beta_1$ & 0.9515 & 0.0000 \\
 & $\nu$ & 6.7019 & 0.0372 \\
Gwalior & $\mu$ & 1.7188 & 0.2359 \\
 & $\omega$ & -0.0945 & 0.1241 \\
 & $\alpha_1$ & 0.2452 & 0.2909 \\
 & $\alpha_2$ & -0.9553 & 0.0249 \\
 & $\gamma_1$ & 0.8511 & 0.6626 \\
 & $\beta_1$ & 0.4025 & 0.0000 \\
 & $\beta_2$ & 0.0000 & 0.0008 \\
 & $\beta_3$ & 0.5782 & 0.0000 \\
 & $\nu$ & 2.6490 & 0.2424 \\
Harda & $\mu$ & 0.8711 & 0.0400 \\
 & $\omega$ & 0.2363 & 0.0003 \\
 & $\alpha_1$ & 0.0550 & 0.0212 \\
 & $\alpha_2$ & -0.3999 & 0.0189 \\
 & $\gamma_1$ & -0.1162 & 0.0239 \\
 & $\gamma_2$ & -0.0036 & 0.0292 \\
 & $\gamma_3$ & 0.3817 & 0.0222 \\
 & $\beta_1$ & 0.9282 & 0.0000 \\
 & $\nu$ & 3.8389 & 1.1641 \\
Indore & $\mu$ & 0.5871 & 0.0065 \\
 & $\omega$ & 0.1350 & 0.0064 \\
 & $\alpha_1$ & 0.2970 & 0.0796 \\
 & $\alpha_2$ & -0.4702 & 0.0646 \\
 & $\alpha_3$ & -0.1087 & 0.0357 \\
 & $\gamma_1$ & -0.2475 & 0.2345 \\
 & $\gamma_2$ & 0.3439 & 0.2553 \\
 & $\beta_1$ & 0.9543 & 0.0000 \\
 & $\nu$ & 4.4511 & 1.7208 \\
Jabalpur & $\mu$ & 0.6748 & 0.0370 \\
 & $\omega$ & 0.1035 & 0.0025 \\
 & $\alpha_1$ & 0.1427 & 0.0078 \\
 & $\alpha_2$ & -0.3794 & 0.0181 \\
 & $\gamma_1$ & -0.1397 & 0.0039 \\
 & $\beta_1$ & 0.9712 & 0.0000 \\
 & $\nu$ & 4.5958 & 2.2368 \\
Jhabua & $\mu$ & 0.5076 & 0.1134 \\
 & $\omega$ & 0.1725 & 0.0009 \\
 & $\alpha_1$ & 0.1712 & 0.0080 \\
 & $\alpha_2$ & -0.5927 & 0.0028 \\
 & $\gamma_1$ & -0.1526 & 0.0114 \\
 & $\gamma_2$ & 0.3716 & 0.0126 \\
 & $\beta_1$ & 0.3800 & 0.0000 \\
 & $\beta_2$ & 0.5574 & 0.0000 \\
 & $\nu$ & 3.5582 & 0.7695 \\
Katni & $\mu$ & 0.0749 & 0.0235 \\
 & $\omega$ & 0.2495 & 0.0004 \\
 & $\alpha_1$ & -0.5497 & 0.0089 \\
 & $\gamma_1$ & -0.3414 & 0.0095 \\
 & $\beta_1$ & 0.9290 & 0.0000 \\
 & $\nu$ & 3.1140 & 0.5479 \\
Khandwa & $\mu$ & 0.9337 & 0.3201 \\
 & $\omega$ & 0.2990 & 0.0889 \\
 & $\alpha_1$ & 0.0385 & 0.0619 \\
 & $\alpha_2$ & -0.3302 & 0.0304 \\
 & $\gamma_1$ & 0.1072 & 0.0388 \\
 & $\beta_1$ & 0.0043 & 0.0232 \\
 & $\beta_2$ & 0.9125 & 0.0009 \\
 & $\nu$ & 6.1522 & 1.6582 \\
Khargone & $\mu$ & 0.5509 & 0.0333 \\
 & $\omega$ & 0.1114 & 0.0018 \\
 & $\alpha_1$ & -0.2222 & 0.0200 \\
 & $\gamma_1$ & -0.3914 & 0.1499 \\
 & $\gamma_2$ & 0.4802 & 0.1336 \\
 & $\beta_1$ & 0.9645 & 0.0000 \\
 & $\nu$ & 5.1578 & 2.7163 \\
Mandla & $\mu$ & 1.4967 & 0.7293 \\
 & $\omega$ & 1.7341 & 0.8989 \\
 & $\alpha_1$ & 0.1264 & 0.2627 \\
 & $\gamma_1$ & -0.6784 & 0.1739 \\
 & $\beta_1$ & 0.0062 & 0.1409 \\
 & $\beta_2$ & 0.5759 & 0.1442 \\
 & $\nu$ & 4.7912 & 2.3894 \\
Mandsaur & $\mu$ & 0.6388 & 0.1627 \\
 & $\omega$ & 0.1646 & 0.0032 \\
 & $\alpha_1$ & 0.8183 & 0.0050 \\
 & $\alpha_2$ & -1.2847 & 0.0030 \\
 & $\alpha_3$ & 0.1335 & 0.0130 \\
 & $\gamma_1$ & -0.3291 & 0.0984 \\
 & $\gamma_2$ & 0.4538 & 0.1060 \\
 & $\beta_1$ & 0.9448 & 0.0000 \\
 & $\nu$ & 3.1061 & 0.4739 \\
Morena & $\mu$ & 1.3886 & 0.8858 \\
 & $\omega$ & 4.7801 & 4.5289 \\
 & $\alpha_1$ & 0.9876 & 0.3061 \\
 & $\gamma_1$ & 0.1262 & 0.2819 \\
 & $\beta_1$ & 0.0000 & 0.9822 \\
 & $\nu$ & 3.1551 & 1.0479 \\
Narmadapuram & $\mu$ & 0.7139 & 0.0281 \\
 & $\omega$ & 0.1379 & 0.0004 \\
 & $\alpha_1$ & -0.2360 & 0.0036 \\
 & $\gamma_1$ & 0.1244 & 0.0108 \\
 & $\beta_1$ & 0.9579 & 0.0000 \\
 & $\nu$ & 3.9004 & 1.9890 \\
Narsinghpur & $\mu$ & 0.2359 & 0.1695 \\
 & $\omega$ & 0.1620 & 0.0054 \\
 & $\alpha_1$ & 0.3469 & 0.1133 \\
 & $\alpha_2$ & -0.1919 & 0.0157 \\
 & $\alpha_3$ & -0.5373 & 0.1184 \\
 & $\gamma_1$ & 0.0974 & 0.0097 \\
 & $\beta_1$ & 0.0000 & 0.0746 \\
 & $\beta_2$ & 0.9474 & 0.0000 \\
 & $\beta_3$ & 0.0000 & 0.0764 \\
 & $\nu$ & 13.5977 & 15.3446 \\
Neemuch & $\mu$ & 0.5389 & 0.0972 \\
 & $\omega$ & 0.2078 & 0.0000 \\
 & $\alpha_1$ & 0.9126 & 0.0002 \\
 & $\alpha_2$ & -1.3260 & 0.0000 \\
 & $\gamma_1$ & -0.1087 & 0.0071 \\
 & $\gamma_2$ & -0.3287 & 0.0031 \\
 & $\gamma_3$ & 0.5125 & 0.0029 \\
 & $\beta_1$ & 0.6178 & 0.0000 \\
 & $\beta_2$ & 0.3144 & 0.0000 \\
 & $\nu$ & 5.0946 & 3.0939 \\
Panna & $\mu$ & 0.8268 & 0.1766 \\
 & $\omega$ & 0.4658 & 0.0369 \\
 & $\alpha_1$ & 0.9591 & 0.0720 \\
 & $\alpha_2$ & -0.4687 & 0.1278 \\
 & $\alpha_3$ & -2.4295 & 0.0307 \\
 & $\gamma_1$ & 0.4023 & 0.2184 \\
 & $\gamma_2$ & -0.3071 & 0.0482 \\
 & $\gamma_3$ & -1.4413 & 0.2304 \\
 & $\beta_1$ & 0.0000 & 0.0109 \\
 & $\beta_2$ & 0.2624 & 0.0002 \\
 & $\beta_3$ & 0.5411 & 0.0000 \\
 & $\nu$ & 2.9240 & 0.3350 \\
Raisen & $\mu$ & 0.3603 & 0.0766 \\
 & $\omega$ & 0.1672 & 0.0011 \\
 & $\alpha_1$ & 0.3210 & 0.0410 \\
 & $\alpha_2$ & -0.5168 & 0.0229 \\
 & $\alpha_3$ & -0.0936 & 0.0399 \\
 & $\gamma_1$ & -0.1604 & 0.0578 \\
 & $\gamma_2$ & 0.2592 & 0.0619 \\
 & $\beta_1$ & 0.9476 & 0.0000 \\
 & $\nu$ & 6.4488 & 3.7346 \\
Rajgarh & $\mu$ & 0.5262 & 0.2165 \\
 & $\omega$ & 0.1097 & 0.0019 \\
 & $\alpha_1$ & 0.4480 & 0.0139 \\
 & $\alpha_2$ & -0.7063 & 0.0083 \\
 & $\gamma_1$ & -0.0134 & 0.1877 \\
 & $\gamma_2$ & 0.1901 & 0.1771 \\
 & $\beta_1$ & 0.9609 & 0.0000 \\
 & $\nu$ & 4.5688 & 2.7639 \\
Ratlam & $\mu$ & 0.2889 & 0.0777 \\
 & $\omega$ & 0.1597 & 0.0016 \\
 & $\alpha_1$ & 0.2819 & 0.0253 \\
 & $\alpha_2$ & -0.5570 & 0.0277 \\
 & $\gamma_1$ & -0.1847 & 0.0289 \\
 & $\gamma_2$ & 0.1080 & 0.0575 \\
 & $\gamma_3$ & 0.1877 & 0.0575 \\
 & $\beta_1$ & 0.9491 & 0.0000 \\
 & $\nu$ & 4.9595 & 1.8556 \\
Rewa & $\mu$ & 1.0743 & 0.0011 \\
 & $\omega$ & 0.0880 & 0.0014 \\
 & $\alpha_1$ & 0.1992 & 0.0032 \\
 & $\alpha_2$ & -0.8325 & 0.0001 \\
 & $\gamma_1$ & 0.0098 & 0.0078 \\
 & $\gamma_2$ & -0.3947 & 0.0072 \\
 & $\gamma_3$ & 0.2048 & 0.0043 \\
 & $\beta_1$ & 0.0000 & 0.0000 \\
 & $\beta_2$ & 0.9079 & 0.0000 \\
 & $\beta_3$ & 0.0454 & 0.0000 \\
 & $\nu$ & 2.6949 & 0.0765 \\
Sagar & $\mu$ & 0.7475 & 0.3783 \\
 & $\omega$ & 0.4708 & 0.3048 \\
 & $\alpha_1$ & 0.5977 & 0.0048 \\
 & $\gamma_1$ & -0.1226 & 0.0284 \\
 & $\beta_1$ & 0.0007 & 0.0195 \\
 & $\beta_2$ & 0.8744 & 0.0566 \\
 & $\nu$ & 5.6674 & 2.0285 \\
Satna & $\mu$ & 0.4007 & 0.0139 \\
 & $\omega$ & 0.1416 & 0.0000 \\
 & $\alpha_1$ & 0.3218 & 0.0004 \\
 & $\alpha_2$ & -0.6282 & 0.0002 \\
 & $\gamma_1$ & -0.0063 & 0.0007 \\
 & $\beta_1$ & 0.9564 & 0.0000 \\
 & $\nu$ & 3.7735 & 1.3081 \\
Sehore & $\mu$ & 1.1099 & 0.3154 \\
 & $\omega$ & 0.2883 & 0.0023 \\
 & $\alpha_1$ & 0.2958 & 0.0757 \\
 & $\alpha_2$ & -0.6320 & 0.0871 \\
 & $\gamma_1$ & -0.2890 & 0.1373 \\
 & $\gamma_2$ & 0.4407 & 0.1428 \\
 & $\beta_1$ & 0.9169 & 0.0000 \\
 & $\nu$ & 6.0675 & 6.5898 \\
Seoni & $\mu$ & 0.9209 & 0.0016 \\
 & $\omega$ & 0.2721 & 0.0000 \\
 & $\alpha_1$ & 0.6001 & 0.0002 \\
 & $\alpha_2$ & -0.6738 & 0.0002 \\
 & $\alpha_3$ & -0.8475 & 0.0001 \\
 & $\gamma_1$ & 0.1309 & 0.0001 \\
 & $\beta_1$ & 0.0005 & 0.0000 \\
 & $\beta_2$ & 0.8890 & 0.0000 \\
 & $\beta_3$ & 0.0006 & 0.0000 \\
 & $\nu$ & 3.0685 & 1.1219 \\
Shahdol & $\mu$ & 0.9027 & 0.4453 \\
 & $\omega$ & 2.6059 & 3.2377 \\
 & $\alpha_1$ & 0.1469 & 0.7206 \\
 & $\gamma_1$ & -0.1046 & 0.4192 \\
 & $\beta_1$ & 0.5991 & 0.4590 \\
 & $\nu$ & 2.0500 & 0.0922 \\
Shivpuri & $\mu$ & 1.0342 & 0.5036 \\
 & $\omega$ & 0.8566 & 0.5984 \\
 & $\alpha_1$ & 0.4600 & 0.1969 \\
 & $\gamma_1$ & -0.0576 & 0.1700 \\
 & $\beta_1$ & 0.1445 & 0.1048 \\
 & $\beta_2$ & 0.6732 & 0.1249 \\
 & $\nu$ & 3.1348 & 0.8724 \\
Sidhi & $\mu$ & 1.6294 & 0.0001 \\
 & $\omega$ & 0.4370 & 0.0000 \\
 & $\alpha_1$ & -0.1126 & 0.0013 \\
 & $\alpha_2$ & -1.4385 & 0.0004 \\
 & $\alpha_3$ & -0.7439 & 0.0026 \\
 & $\gamma_1$ & 0.3529 & 0.0032 \\
 & $\beta_1$ & 0.2141 & 0.0000 \\
 & $\beta_2$ & 0.1251 & 0.0000 \\
 & $\beta_3$ & 0.4474 & 0.0000 \\
 & $\nu$ & 7.4024 & 0.2276 \\
Tikamgarh & $\mu$ & 0.1466 & 0.1160 \\
 & $\omega$ & 0.0125 & 0.0007 \\
 & $\alpha_1$ & -0.2010 & 0.0069 \\
 & $\gamma_1$ & 0.3773 & 0.0564 \\
 & $\gamma_2$ & -0.6439 & 0.0038 \\
 & $\gamma_3$ & 0.3750 & 0.0754 \\
 & $\beta_1$ & 0.9863 & 0.0000 \\
 & $\nu$ & 3.4621 & 0.7346 \\
Ujjain & $\mu$ & 0.5904 & 0.0980 \\
 & $\omega$ & 0.2189 & 0.0017 \\
 & $\alpha_1$ & 0.2934 & 0.0167 \\
 & $\alpha_2$ & -0.5475 & 0.0198 \\
 & $\gamma_1$ & 0.1249 & 0.0181 \\
 & $\beta_1$ & 0.9361 & 0.0000 \\
 & $\nu$ & 6.6217 & 7.1435 \\
Umaria & $\mu$ & 0.6431 & 0.0000 \\
 & $\omega$ & 2.2796 & 0.0068 \\
 & $\alpha_1$ & 2.0619 & 0.0000 \\
 & $\alpha_2$ & 2.3995 & 0.0000 \\
 & $\gamma_1$ & -0.3780 & 0.0108 \\
 & $\gamma_2$ & -0.1801 & 0.0005 \\
 & $\gamma_3$ & -0.8426 & 0.0015 \\
 & $\beta_1$ & 0.0000 & 0.0021 \\
 & $\beta_2$ & 0.0000 & 0.0009 \\
 & $\beta_3$ & 0.3495 & 0.0001 \\
 & $\nu$ & 87.0691 & 25.5394 \\
Vidisha & $\mu$ & 0.3650 & 0.7310 \\
 & $\omega$ & 0.1295 & 0.0119 \\
 & $\alpha_1$ & 0.2284 & 0.1257 \\
 & $\alpha_2$ & -0.4570 & 0.1479 \\
 & $\gamma_1$ & 0.0998 & 0.0091 \\
 & $\beta_1$ & 0.9595 & 0.0000 \\
 & $\nu$ & 6.3619 & 10.1387 \\
\hline
\end{longtable}
}

\clearpage

\bibliography{references}

\end{document}